\pdfoutput=1
\documentclass[11pt]{article}

\newif\ifanonym
\anonymfalse

\usepackage[margin=1in]{geometry}
\usepackage[T1]{fontenc}
\usepackage{lmodern}
\usepackage{microtype}
\usepackage{amsmath,amssymb,amsthm,mathtools}
\usepackage{booktabs,array,tabularx}
\usepackage{enumitem}
\usepackage{algorithm}
\usepackage{algpseudocode}
\algnewcommand\Input{\item[\textbf{Input:}]}
\algnewcommand\Output{\item[\textbf{Output:}]}
\usepackage{xcolor}
\usepackage{colortbl}
\usepackage{graphicx}
\usepackage{tikz}
\usetikzlibrary{arrows.meta}
\usepackage{hyperref}
\usepackage[nameinlink,capitalise,noabbrev]{cleveref}

\makeatletter
\providecommand{\theHALG@line}{\thealgorithm.\arabic{ALG@line}}
\makeatother

\hypersetup{
  colorlinks=true,
  linkcolor=blue!55!black,
  citecolor=green!45!black,
  urlcolor=magenta!55!black,
  pdfauthor={Anonymous},
  pdftitle={Near-Optimal Non-Adaptive Recovery for Edit Distance and Dynamic Time Warping}
}

\setlist[itemize]{leftmargin=*,topsep=3pt,itemsep=2pt}
\setlist[enumerate]{leftmargin=*,topsep=3pt,itemsep=2pt}
\allowdisplaybreaks

\usepackage{aliascnt}
\newtheorem{theorem}{Theorem}[section]
\newcommand{\newaliasedtheorem}[2]{%
  \newaliascnt{#1}{theorem}%
  \newtheorem{#1}[#1]{#2}%
  \aliascntresetthe{#1}%
}
\newaliasedtheorem{lemma}{Lemma}
\newaliasedtheorem{proposition}{Proposition}
\newaliasedtheorem{corollary}{Corollary}
\theoremstyle{definition}
\newaliasedtheorem{definition}{Definition}
\newaliasedtheorem{example}{Example}
\newaliasedtheorem{remark}{Remark}

\newcommand{\eps}{\varepsilon}
\newcommand{\bits}{\{0,1\}}
\newcommand{\R}{\mathbb R}
\newcommand{\ed}{d_{\mathrm{ed}}}
\newcommand{\dtw}{d_{\mathrm{DTW}}}
\newcommand{\sdtw}{\widetilde d_{\mathrm{DTW}}}
\newcommand{\erp}[1]{d_{\mathrm{ERP},#1}}
\newcommand{\pre}[2]{#1_{\le #2}}
\newcommand{\suf}[2]{#1_{>#2}}
\newcommand{\subseq}{\preceq}

\usepackage{etoolbox}
\makeatletter
\patchcmd{\l@section}{1.0em}{0.4em}{}{}%
\makeatother

\title{Near-Optimal Non-Adaptive Recovery for Edit Distance and\\ Dynamic Time Warping}
\ifanonym
  \author{Anonymous submission}
\else
  \author{
    Zhuangfei Hu\thanks{HKUST (Guangzhou)}
    \and Xinda Li\thanks{University of Waterloo}
    \and David Woodruff\thanks{Carnegie Mellon University and Google Research}
    \and Hongyang Zhang\footnotemark[2]%
    \and Shufan Zhang\footnotemark[2]%
  }
  \hypersetup{pdfauthor={Zhuangfei Hu, Xinda Li, David Woodruff, Hongyang Zhang, Shufan Zhang}}
\fi
\date{}

\begin{document}
\maketitle
\begin{abstract}
A sequence can be represented by the vector of its distances to fixed comparison sequences, called anchors. Such distance embeddings feed standard learning and data-mining algorithms, and metric indexes store the same vectors for similarity search. The embedding is lossless only if the sequence can be reconstructed from the vector of distances, which raises the question of how many anchors are needed when the inputs are binary sequences of length at most a known bound $n$. Hu et al. (ITCS 2023) answered this for adaptive queries: $n+O(1)$ suffice for both edit distance and dynamic time warping (DTW), the latter with one auxiliary character outside the binary input alphabet.  An anchor embedding, however, requires the queries to be fixed in advance, so only non-adaptive bounds apply, and their non-adaptive constructions required quadratically many queries when restricted to $\{0,1\}$ for edit distance or to a single auxiliary character for DTW. Hu et al. asked whether these two constrained-alphabet bounds could be reduced to linear.  We resolve this question with $2n+2$ edit-distance queries of length $2n$, which use no auxiliary character, and at most $3n$ DTW queries of length at most $n$, using only the auxiliary character $1/2$.  Both bounds come within a logarithmic factor of the $\Omega(n/\log n)$ counting lower bound.  The two constructions share one design, an alternating query prefix followed by a constant suffix.  We prove that an optimal alignment splits at an input prefix selected by a simple rule, so the answers reveal character counts or equal-adjacent-pair counts in input prefixes.  Differences of these counts recover successive bits or two-bit blocks.  The method also gives recovery results for weighted edit costs, insertion--deletion and longest common subsequence oracles, edit distance with real penalty (ERP), and $p$-DTW for fixed finite $p$.
\end{abstract}

\newpage
\setcounter{tocdepth}{2}
\tableofcontents
\newpage

\section{Introduction}
\label{sec:introduction}

Many machine-learning algorithms for strings and time series operate on numerical vectors rather than on the sequences themselves~\cite{WuEtAl2019,CorsoEtAl2021,GuoLiangHou2022,WeiEtAl2024,WuEtAl2018}.  One natural representation, also called a dissimilarity embedding~\cite{IwanaEtAl2017}, fixes a collection of comparison sequences, or anchors, $Q=(q_1,\ldots,q_K)$ and maps an input sequence $s$ to its distances from the anchors, $\Phi_Q(s)=\bigl(d(q_1,s),\ldots,d(q_K,s)\bigr)$. Such a map needs no training and applies to any distance oracle $d$.  Input sequences become vectors of dimension $K$, and each entry $d(q_i,s)$ is the distance from the anchor $q_i$ to the sequence $s$.  When $d$ is a metric, the triangle inequality gives $|d(q,s)-d(q,s')|\le d(s,s')$, so nearby inputs stay nearby in the embedding. The same ideas have been also explored for similarity search in databases. Metric indexes such as LAESA store, for every object, its distances to a fixed set of anchors and use exactly this inequality to prune candidates without evaluating $d$~\cite{MicoOncinaVidal1994,ChavezEtAl2001,HjaltasonSamet2003TODS,ChenEtAl2017Pivot}, and embedding methods such as FastMap and Lipschitz embeddings likewise map objects to vectors through such distances for indexing and data mining~\cite{FaloutsosLin1995,HjaltasonSamet2003PAMI}.

Motivated by these applications in practice, in this paper, we study the problem of exact recovery of an unknown input sequence $s$ from a distance oracle.  Here $s$ is a binary sequence of length at most $n$, the oracle returns $d(q,s)$ for any query sequence $q$, and the goal is to determine $s$ with as few queries as possible. When the input sequence can be exactly recovered with a fixed anchor set $Q$, that is, with non-adaptive queries chosen before any answer is seen, this set forms a \emph{lossless} embedding, since $\Phi_Q$ is then injective on $\bits^{\le n}$. An exact recovery algorithm using fixed queries $q_1,\ldots,q_K$ can reconstruct a sequence $s$ from the stored distances $d(q_1,s),\ldots,d(q_K,s)$ alone. Consequently, two distinct sequences must differ in at least one of these stored distances.

Among the instantiations of the exact recovery problem, the simplest uses Hamming distance, which always compares the $i$th query character with the $i$th input character.  More generally, a \emph{decomposable} distance~\cite{HuEtAl2023} has the form $d(x,y)=\sum_i f(x_i,y_i)$, so changing one query character changes only one term of the sum.  For a decomposable distance on $\bits^n$, non-adaptive recovery reduces to the classical coin-weighing problem~\cite{ErdosRenyi1963}, and $O(n/\log n)$ fixed queries suffice~\cite{Lindstrom1964,CantorMills1966}.

We are particularly interested in edit distance on strings and dynamic time warping (DTW) on time series.  They are among the most widely used distances in their domains and standard similarity measures for string and time-series data~\cite{GravanoEtAl2001,YiJagadishFaloutsos1998,Keogh2002,DingEtAl2008,WuEtAl2019,WuEtAl2018}. The edit distance $\ed(x,y)$ is the minimum number of insertions, deletions, and substitutions that transform $x$ into $y$.  The DTW distance $\dtw(x,y)$ is the minimum $\ell_1$ distance between two equal-length expansions of $x$ and $y$, where an expansion repeats each character an arbitrary positive number of times.  Using $\ell_p$ instead of $\ell_1$ gives the $p$-DTW distance. Edit distance and DTW do not have this fixed-position structure and are called \emph{non-decomposable}~\cite{HuEtAl2023}.  Changing one query character can change how characters are aligned even far from that position.  The oracle returns only the optimal alignment cost, without revealing the alignment itself, so changes in the answers are harder to associate with individual input characters.

Exact recovery from non-decomposable distances was first studied by Hu et al.~\cite{HuEtAl2023}.  They showed that $\Omega(n/\log n)$ queries are necessary whenever each answer takes one of $\operatorname{poly}(n)$ values, as it does for queries of length $O(n)$ over a constant alphabet, and gave adaptive algorithms within a logarithmic factor of this bound, using $n+2$ queries for edit distance and $n+1$ for DTW, the latter with one auxiliary character, that is, a query character outside the binary input alphabet.  These algorithms do not give an embedding, since an adaptive algorithm chooses each query after seeing the earlier answers, so it compares different inputs with different anchors.

Non-adaptively, Hu et al. obtained linear bounds only with auxiliary characters in the query alphabet, using $n+1$ queries for edit distance with one such character and $n+2$ for DTW with two. However, an auxiliary character requires the oracle to accept a symbol absent from the input data, so we ask how many queries suffice under the minimum alphabet extension. For DTW, Hu et al. proved binary queries cannot recover every input, making one auxiliary character necessary.  With zero auxiliary characters for edit distance and one for DTW, their non-adaptive bounds were $(n^2+3n)/2$ and $n^2+n$ queries, respectively.  They asked the following question, which Woodruff's DIMACS talk~\cite[18:49 and 21:44]{Woodruff2024DistanceOraclesTalk} also highlights as Open Questions~2 and~3:
\begin{quote}
\itshape With no auxiliary character for edit distance and one for DTW, can every binary input sequence of length at most $n$ be recovered with $O(n)$ non-adaptive queries?
\end{quote}
In this paper, we answer this question in the affirmative for both distances, with $O(n)$ deterministic non-adaptive queries---matching the adaptive linear order under the minimum alphabet extension---using binary queries for edit distance and adding only the midpoint $1/2$ for DTW. Both constructions build on a structural property of edit distance and DTW.  Our queries exploit it through a common query design that extends to other distance oracles sharing the same property, such as edit distance with weighted cost, insertion--deletion, longest common subsequence, edit distance with real penalty, and $p$-DTW.

\subsection{Our Results}
\label{sec:intro-results}

Our first result improves the non-adaptive query upper bound for binary edit-distance recovery without auxiliary characters from quadratic to linear.

\begin{theorem}[Edit-distance recovery, informal]
\label{thm:intro-edit}
For every $n\ge1$, at most $2n+2$ deterministic non-adaptive binary queries, each of length $2n$, recover every unknown input sequence in $\bits^{\le n}$, including the empty sequence.  The queries use no auxiliary character.
\end{theorem}

We next turn to DTW.  Hu et al.~\cite{HuEtAl2023} showed that there exist two distinct nonempty binary input sequences $s$ and $s'$ such that $\dtw(q,s)=\dtw(q,s')$ for every nonempty binary query $q$.  Thus binary queries alone cannot guarantee exact recovery of every input sequence, and at least one auxiliary character is necessary in general.  The next result shows that one is also sufficient with linearly many queries.

\begin{theorem}[DTW recovery, informal]
\label{thm:intro-dtw}
For every $n\ge1$, at most $2n+2\lfloor n/2\rfloor\le3n$ deterministic non-adaptive queries recover every nonempty binary input sequence of unknown length at most $n$. Every query has length at most $n$; the family uses no auxiliary character other than $1/2$.
\end{theorem}

\begin{table}[H]
\centering
\footnotesize
\caption{Non-adaptive recovery of binary input sequences of length at most $n$.  Every feasible exact-recovery row shown is subject to the $\Omega(n/\log n)$ information lower bound.  The entry \emph{impossible} means that distinct binary input sequences are oracle-equivalent even when arbitrary binary queries are allowed.  Here $(p\text{-})\mathrm{DTW}$ includes ordinary DTW at $p=1$.}
\label{tab:comparison}
\begin{tabular}{@{}llllll@{}}
\toprule
Dissimilarity & Construction & Aux. characters & Queries & Max. query length & Recovery\\
\midrule
Edit & \cite{HuEtAl2023} & 1 & $n+1$ & $n$ & exact\\
Edit & \cite{HuEtAl2023} & 0 & $(n^2+3n)/2$ & $n$ & exact\\
Edit & \cite{RuthLladser2023} & 0 & $O(n^2)$ & $n$ & exact\\
Edit & \textbf{This paper} & 0 & \textbf{$2n+2$} & $2n$ & exact\\
$(p\text{-})\mathrm{DTW}$ & \cite{HuEtAl2023} & 0 & --- & arbitrary & impossible\\
$(p\text{-})\mathrm{DTW}$ & \cite{HuEtAl2023} & 0 & $2n$ & $O(n)$ & equivalence class\\
$(p\text{-})\mathrm{DTW}$ & \cite{HuEtAl2023} & 2 & $n+2$ & $n$ & exact\\
$(p\text{-})\mathrm{DTW}$ & \cite{HuEtAl2023} & 1 & $n^2+n$ & $n$ & exact\\
$(p\text{-})\mathrm{DTW}$ & \textbf{This paper} & 1 & \textbf{$2n+2\lfloor n/2\rfloor$} &
$n$ & exact\\
\bottomrule
\end{tabular}
\end{table}

The two bounds are instances of a common structural property.  For $0\le r\le |s|$, write $s_{\le r}$ for the prefix of $s$ consisting of its first $r$ characters and $s_{>r}$ for the suffix consisting of the remaining characters.

\begin{proposition}[Latent decomposition, informal]
\label{prop:intro-latent}
For edit distance and DTW, fix an input sequence $s$ and split a query as $q=uv$.  Every optimal alignment of $q$ with $s$ crosses from $u$ to $v$ at some position $r$ of $s$, and its cost splits into the cost of aligning $u$ with $s_{\le r}$ plus the cost of aligning $v$ with the rest of $s$, up to a constant amount of information about how the alignment crosses this boundary.
\end{proposition}

We call a distance with this property \emph{latently decomposable}.  The answer is therefore a minimum over $r$, and our recovery method designs the suffix $v$ so that a useful position $r$ attains this minimum.  The resulting answer reveals a \emph{prefix statistic} of the input sequence, that is, a number determined by the prefix $s_{\le r}$ alone.  \Cref{sec:latent} gives the formal definition.

\paragraph{Extensions.} The same method gives $O(n)$-query recovery for edit distance with any fixed known substitution cost in $(0,2]$, insertion--deletion and longest common subsequence (LCS) oracles, the latter underlying the LCSS similarity for trajectories~\cite{VlachosKolliosGunopulos2002} (\cref{thm:weighted-edit-recovery,cor:indel-recovery,thm:lcs-recovery}).  It also covers, for every fixed known $g\in(0,1)$, edit distance with real penalty (ERP)~\cite{ChenNg2004}, introduced for time-series retrieval, which charges an unmatched element its distance to the gap value $g$ (\cref{thm:erp-recovery}), and $p$-DTW for every fixed known $1\le p<\infty$ (\cref{thm:pdtw-recovery}).  Over a fixed known finite alphabet $\Gamma$, the same construction applied to each pair of characters gives $O(|\Gamma|^2n)$-query edit-distance recovery (\cref{thm:finite-alphabet}).  For ERP with $g\in\{0,1\}$, exact recovery is impossible for $n\ge2$ (\cref{rem:erp-endpoints}).

\subsection{Our Techniques}
\label{sec:intro-techniques}

Write a query as $q=uv$.  We call the varying prefix $u$ the \emph{probe} and the simple suffix $v$ the \emph{guard}.  Given the structural property of latent decomposition, the query answer is a minimum over the positions of $s$ at which an alignment can cross from the probe to the guard.  We choose the guard so that one such position, given by an explicit rule, attains this minimum.  At that position the query answer equals a known offset plus a prefix statistic of $s$, and comparing the answers to two queries reveals the next one or two bits of $s$.

\begin{figure}[t]
\centering
\begin{tikzpicture}[
  x=0.90cm,y=0.78cm,
  every node/.style={font=\footnotesize},
  candidate/.style={draw=black!38,line width=0.35pt},
  certified/.style={draw=blue!65!black,line width=0.8pt},
  profile/.style={-{Latex[length=1.8mm]},line width=0.55pt}
]
  \node[anchor=west,font=\normalsize\bfseries] at (0,1.80) {(a) Edit distance};
  \node at (4,1.38) {alternating probe};
  \node at (9,1.38) {constant guard};
  \node[anchor=east] at (1.55,0.90) {query};
  \foreach \i/\sym in {0/0,1/1,2/0,3/1,4/0,5/0,6/0,7/0,8/0,9/0}{
    \draw (2+\i,0.66) rectangle (3+\i,1.14);
    \node at (2.5+\i,0.90) {$\sym$};
  }
  \draw[line width=0.9pt] (6,0.60)--(6,1.20);
  \node[anchor=east] at (1.55,-0.30) {input};
  \foreach \i/\sym in {0/1,1/1,2/0,3/1}{
    \draw (4+\i,-0.54) rectangle (5+\i,-0.06);
    \node at (4.5+\i,-0.30) {$\sym$};
  }
  \foreach \xcut in {4,5,7,8}{
    \draw[candidate] (6,0.66)--(\xcut,-0.06);
  }
  \draw[certified] (6,0.66)--(6,-0.06);
  \node[blue!65!black] at (6,-0.87) {position that attains the minimum};
  \draw[profile] (8.35,-0.30)--(8.95,-0.30);
  \node[anchor=west] at (9.10,-0.12) {the answer exposes the number};
  \node[anchor=west] at (9.10,-0.50) {of $1$s in the prefix $11$};

  \node[anchor=west,font=\normalsize\bfseries] at (0,-1.55) {(b) Dynamic time warping};
  \node at (4,-1.97) {alternating probe};
  \node at (7.6,-1.97) {midpoint guard};
  \node[anchor=east] at (1.55,-2.45) {query};
  \foreach \i/\sym in {0/0,1/\mu,2/0,3/\mu,4/\mu,5/\mu}{
    \draw (2+\i,-2.69) rectangle (3+\i,-2.21);
    \node at (2.5+\i,-2.45) {$\sym$};
  }
  \draw[line width=0.9pt] (6,-2.75)--(6,-2.15);
  \node[anchor=east] at (1.55,-3.65) {input};
  \foreach \i/\sym in {0/0,1/0,2/1,3/1,4/0}{
    \draw (3+\i,-3.89) rectangle (4+\i,-3.41);
    \node at (3.5+\i,-3.65) {$\sym$};
  }
  \foreach \xcut in {4,5,7,8}{
    \draw[candidate] (6,-2.69)--(\xcut,-3.41);
  }
  \draw[certified] (6,-2.69)--(6,-3.41);
  \node[blue!65!black] at (6,-4.22) {position that attains the minimum};
  \draw[profile] (8.35,-3.65)--(8.95,-3.65);
  \node[anchor=west] at (9.10,-3.47) {the answer exposes the number};
  \node[anchor=west] at (9.10,-3.85) {of $11$ pairs in the prefix $001$};
\end{tikzpicture}
\caption{One query of each construction.  (a) The edit-distance query $0101\,0^6$ and the input sequence $1101$.  (b) The DTW query $0\mu0\mu\,\mu^2$ and the input sequence $00110$, where $\mu=1/2$.}
\label{fig:intro-probe-guard}
\end{figure}
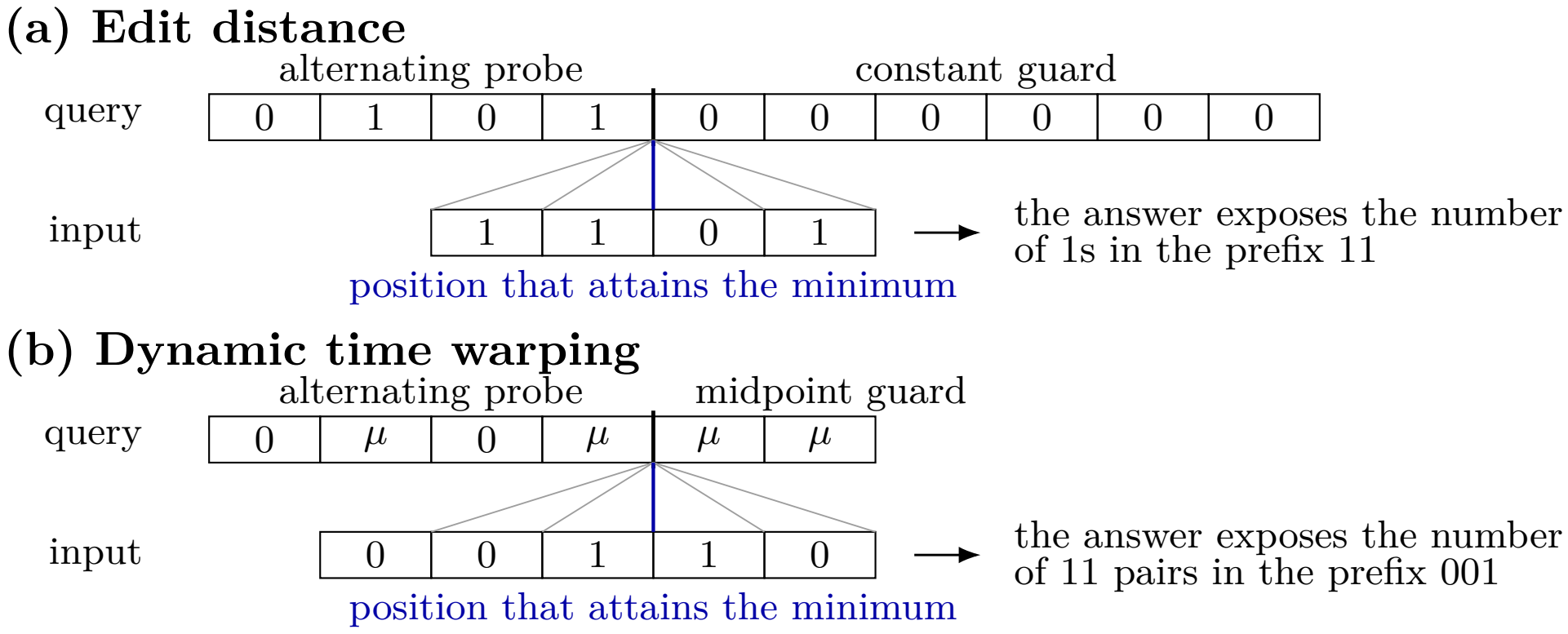

\Cref{fig:intro-probe-guard} previews one query of each construction.  In panel~(a) the probe is $0101$, the guard is $0^6$, and the input sequence is $1101$.  The guard makes the highlighted position, which follows the prefix $11$, attain the minimum, and the answer exposes the number of $1$s in that prefix.  In panel~(b) the probe is $0\mu0\mu$ with $\mu=1/2$, the guard is $\mu\mu$, and the input sequence is $00110$.  The highlighted position follows the prefix $001$, and the answer exposes the number of $11$ pairs in that prefix. Replacing each $0$ of the probe by $1$ exposes the number of $00$ pairs.

The queries depend only on $n$, whereas the minimizing cut may depend on the unknown sequence $s$.  For each $s$, we prove that the cut specified by our rule attains the minimum cost.  Other cuts may attain the same cost.  The two constructions differ in how the minimizing cut is identified.

Throughout, fix an unknown input sequence $s=s_1\cdots s_m$ with $m\le n$. Write $\#_c(w)$ for the number of occurrences of the character $c$ in a word $w$.

\subsubsection{Edit distance}
\label{sec:intro-techniques-edit}

\paragraph{Intuition.} A constant query $c^k$ with $k\ge m$ returns $k-\#_c(s)$.  This is a whole-sequence count, and it is independent of the order of the bits.  Our construction recovers the order by extracting counts over input prefixes.  Let $\alpha=0101\cdots$ be the infinite alternating word and let $\alpha_{\le t}$ denote its prefix of length $t$.  Assign the bits of $s$ to positions of $\alpha$ from left to right, each bit taking the earliest position that carries the same bit and lies after the position of its predecessor.  Let $\pi_i(s)$ be the position assigned to $s_i$.  Consecutive assigned positions differ by at most two, so $\pi_i(s)\le2i\le2n$.  The assigned positions determine the input sequence, because $s_i=\alpha_{\pi_i(s)}$.  For $s=1101$ they are $2,4,5,6$. Below, comparing two query answers tests whether one position $t$ is assigned.

\paragraph{Queries.} For $t\ge1$, let $y_t=\alpha_t$ and $\bar y_t=1-y_t$, with $\bar y_{-1}=1$ and $\bar y_0=0$. With $L=2n$, the queries are
\begin{equation}
 q_{-1}=1^L,\qquad q_0=0^L,\qquad
 q_t=\alpha_{\le t}\bar y_t^{\,L-t}\quad(1\le t\le2n).
 \label{eq:intro-edit-query}
\end{equation}
For $t\ge1$, the probe $\alpha_{\le t}$ is followed by a constant guard of the opposite bit: the probe aligns with the prefix $s_{\le r}$ assigned within $\alpha_{\le t}$, and the guard costs $(L-t)-\#_{\bar y_t}(s_{>r})$ on $s_{>r}$.  Write $Z_t=\ed(q_t,s)$.

\paragraph{Decoder.} For $t=1,\ldots,2n$ in order, the decoder appends $y_t$ to its output exactly when $Z_{t-2}-Z_t=1$.  It does not need to know $m$.

\paragraph{Example.} Let $s=1101$ and $n=5$, so $L=10$.  The constant queries return $Z_{-1}=7$ and $Z_0=9$, and the remaining answers are
\[
\begin{array}{c|rrrrrrrrrr}
t&1&2&3&4&5&6&7&8&9&10\\ \hline
y_t&0&1&0&1&0&1&0&1&0&1\\
Z_t&7&8&7&7&6&6&6&6&6&6\\
Z_{t-2}-Z_t&0&1&0&1&1&1&0&0&0&0
\end{array}
\]
The difference is one at $t=2,4,5,6$, the assigned positions, and the decoder outputs $y_2y_4y_5y_6=1101$.  All later differences are zero, so the output ends by itself.

\paragraph{Correctness of the decoder.} Let $J_t$ be the number of bits of $s$ assigned to positions in $\alpha_{\le t}$. Let $B_t$ be the number of occurrences of $y_t$ in $s_{\le J_t}$, and set $J_0=0$ and $B_{-1}=B_0=0$.

We first establish the following identity for the query answers.  We outline its proof below and then use it to justify the decoder.  The full proof appears in \cref{lem:edit-answer-profile}.
\begin{equation}
 Z_t=L-\#_{\bar y_t}(s)-B_t .
 \label{eq:intro-edit-answer}
\end{equation}
To prove this identity, consider any alignment of $q_t=\alpha_{\le t}\bar y_t^{\,L-t}$ with $s$. Split it at the boundary between $\alpha_{\le t}$ and the constant suffix, and let $r$ be the number of input characters before this split.  The two parts then align $\alpha_{\le t}$ with $s_{\le r}$ and the constant suffix with $s_{>r}$.  The prefix part costs at least $\ed(\alpha_{\le t},s_{\le r})$.  A constant word satisfies $\ed(c^k,w)\ge k-\#_c(w)$, because only occurrences of $c$ can be matched at no cost. Applying this bound to the guard and adding the two lower bounds shows that the alignment costs at least
\[
\begin{aligned}
 &\ed(\alpha_{\le t},s_{\le r})+(L-t)-\#_{\bar y_t}(s_{>r})\\
 &\quad =\ed(\alpha_{\le t},s_{\le r})+(L-t)
          -\bigl(\#_{\bar y_t}(s)-\#_{\bar y_t}(s_{\le r})\bigr)\\
 &\quad =L-t-\#_{\bar y_t}(s)+F_t(r),
\end{aligned}
\]
where
\[
 F_t(r)=\ed(\alpha_{\le t},s_{\le r})+\#_{\bar y_t}(s_{\le r}).
\]
All dependence on the cut $r$ is now in $F_t(r)$. The key lemma is that $J_t$ minimizes $F_t$.  For $r\le J_t$ this is a counting argument, because $s_{\le r}$ is a subsequence of $\alpha_{\le t}$.

For $r>J_t$, we need to prove $F_t(r)\ge F_t(J_t)$.  Fix an optimal alignment from $\alpha_{\le t}$ to $s_{\le r}$.  Let $E$ be the subsequence of $s_{\le r}$ consisting, in order, of the input characters aligned with identical characters in $\alpha_{\le t}$.  We will bound $\#_{y_t}(E)$, the number of exact $y_t/y_t$ matches in this alignment.

The greedy assignment to $\alpha$ places exactly $B_t$ occurrences of $y_t$ from $s_{\le r}$ within the first $t$ positions.  Since $E$ is a subsequence of $\alpha_{\le t}$, the greedy assignment of $E$ places all $\#_{y_t}(E)$ occurrences within the first $t$ positions.  To bound $\#_{y_t}(E)-B_t$, consider deleting from $s_{\le r}$ the input characters outside exact matches, thereby obtaining $E$.  After each deletion, we recompute the greedy assignment of the remaining word.  The key fact is that one deletion can increase the number of $y_t$'s within the first $t$ positions by at most one, and only if the deleted bit is $\bar y_t$ (\cref{lem:edit-deletion}).

Every $\bar y_t$ removed from $s_{\le r}$ to form $E$ is aligned with a gap or with $y_t$ in the fixed alignment.  Each such input character therefore contributes one insertion of $\bar y_t$ or one substitution from $y_t$ to $\bar y_t$. Consequently, $\#_{y_t}(E)-B_t$ is at most the number of these insertions and substitutions (\cref{lem:edit-exact-match}).  The cost calculation in \cref{lem:edit-later-cuts} uses this bound to prove $F_t(r)\ge F_t(J_t)$.

Finally, the cut at $J_t$ attains the lower bound: $s_{\le J_t}$ is a subsequence of $\alpha_{\le t}$, so $F_t(J_t)$ equals $(t-J_t)+\#_{\bar y_t}(s_{\le J_t})$, i.e., $t-B_t$, and the guard covers $s_{>J_t}$, making the guard bound tight (\cref{lem:edit-guard-covers-suffix}).  This completes the proof of the answer formula.

With this identity established, we now justify the decoder's test $Z_{t-2}-Z_t=1$. The queries $q_{t-2}$ and $q_t$ have the same guard bit, so $\#_{\bar y_t}(s)$ cancels.  Moving from $t-2$ to $t$ adds the positions $t-1$ and $t$, and only position $t$ carries $y_t$. Hence the count grows by one exactly when position $t$ is assigned:
\begin{equation}
 Z_{t-2}-Z_t=B_t-B_{t-2}=J_t-J_{t-1}\in\{0,1\}.
 \label{eq:intro-edit-profile}
\end{equation}
The sequence $B_t$ is not monotone, because the counted bit alternates with $t$.  In the example, $B_1,\ldots,B_6$ are $0,1,0,2,1,3$, which is nondecreasing along odd and along even indices separately.

\subsubsection{Dynamic time warping}
\label{sec:intro-techniques-dtw}

\paragraph{Intuition.} Set $\mu=1/2$ and double all DTW answers.  Then comparing $\mu$ with either bit costs one, unequal bits cost two, and equal bits cost zero.  Thus aligning a midpoint block $\mu^k$ with any nonempty binary word $w$ costs $\max\{k,|w|\}$, independent of the bits of $w$. A \emph{run} is a maximal block of consecutive identical characters; for example, $0011100=00\mid111\mid00$ has run lengths $2,3,2$. The first bit and run lengths determine a binary word.  Each run of $k$ bits contains $k-1$ adjacent equal pairs.  Let $N_{bb}(w)$ be the number of adjacent pairs $bb$ in a binary word $w$. The queries $P_{a,i}$ below expose $N_{00}$ and $N_{11}$ of input prefixes whose lengths grow in steps of two.  These counts determine the bits.  If the recovered prefix ends in $z$ and the next two bits are $xy$, the pair $(N_{00},N_{11})$ grows by
\begin{equation}
\begin{array}{c|cccc}
z & xy=00 & xy=01 & xy=10 & xy=11\\
\hline
0 &(2,0)&(1,0)&(0,0)&(0,1)\\
1 &(1,0)&(0,0)&(0,1)&(0,2)
\end{array}
\label{eq:intro-dtw-table}
\end{equation}
and the entries in each row are distinct.

\paragraph{Queries.} Let $T_{b,k}=b\mu^k$ for $b\in\bits$ and $0\le k\le n-1$. For $a\in\bits$ and $1\le i\le\lfloor n/2\rfloor$, let
\begin{equation}
 P_{a,i}=U_{a,i}\mu^{C_i},
 \qquad U_{a,i}=(a\mu)^i,
 \qquad C_i=n-2i.
 \label{eq:intro-dtw-query}
\end{equation}
The probe $U_{a,i}$ alternates the bit $a$ with the midpoint, and the guard is the constant suffix $\mu^{C_i}$.  The probe counts the adjacent equal pairs of the bit $1-a$ in an input prefix.  The guard removes the remaining input characters from the count, at a cost that depends only on their number.  The queries are all $T_{b,k}$ and all $P_{a,i}$, $2n+2\lfloor n/2\rfloor$ in total.

\paragraph{Decoder.} All three stages run after the whole batch of answers has returned.
\begin{enumerate}
\item \emph{Calibration.}  The answers $2\dtw(T_{b,0},s)=2\#_{1-b}(s)$ give both character counts and $m$.  Let $b_0=s_1$ and let $\ell$ be the length of the first run. The answer $2\dtw(T_{b_0,k},s)$ equals $k$ exactly when $k\ge m-\ell$, and for the other bit $1-b_0$ the answer is never $k$.  The decoder identifies $b_0$ as the bit whose answer list contains such an equality.  If $k_0$ is its first such index, then $\ell=m-k_0$.
\item \emph{Prefix statistics.}  Set $h_i=m-C_i$; we call $h_i$ a \emph{usable cut} if $h_i\ge\ell+1$.  At a usable cut, $s_{\le h_i}$ contains both bits, so the decoder can apply the answer formulas below for both $a=0$ and $a=1$. Subtracting a known offset from $2\dtw(P_{0,i},s)$ and $2\dtw(P_{1,i},s)$ gives $N_{11}(s_{\le h_i})$ and $N_{00}(s_{\le h_i})$.
\item \emph{Blocks.}  Consecutive usable cuts differ by two, so consecutive pairs of counts give the next two bits through \cref{eq:intro-dtw-table}.  If $\ell\ge m-1$, calibration already gives $s$ and the decoder stops.  Otherwise the first usable cut is $\ell+1$ or $\ell+2$, and the prefix of length $\ell+1$ is known from calibration. If it is $\ell+2$, with $a_0=1-b_0$, the one new bit is $a_0$ exactly when $N_{a_0a_0}(s_{\le\ell+2})=1$.  A last bit beyond the final usable cut is determined by the character counts.
\end{enumerate}

\paragraph{Example.} Let $s=00110$ and $n=6$.  The answers to $T_{0,0}$ and $T_{1,0}$ are $4$ and $6$, so the input sequence has two ones and three zeros, and $m=5$.  The answers $2\dtw(T_{0,k},s)$ for $k=0,\ldots,5$ are $4,3,3,3,4,5$.  They equal $k$ from $k=3$ on, so $b_0=0$ and $\ell=5-3=2$, and the decoder knows the prefix $001$.  The cuts are $h_1=1$, $h_2=3$, and $h_3=5$, of which the last two are usable.  The answers to $P_{0,i}$ and $P_{1,i}$ give $(N_{00},N_{11})=(1,0)$ at $h_2$ and $(1,1)$ at $h_3$.  The difference is $(0,1)$ and the known prefix ends in $z=1$, so \cref{eq:intro-dtw-table} gives $xy=10$ and the decoder outputs $00110$.

\paragraph{Correctness of the decoder.} A DTW comparison is a \emph{warping path} through the grid of position pairs (\emph{cells}), stepping forward in either sequence or both; cells for one query position form a \emph{row}. For the probe, fix $a\in\bits$ and let $b=1-a$.  For every nonempty binary word $w$ that contains $a$,
\begin{equation}
 2\dtw(U_{a,i},w)\ge i+N_{bb}(w)+\eta_a(w),
 \qquad\text{with equality if }|w|\le2i.
 \label{eq:intro-dtw-run}
\end{equation}
Here $\eta_a(w)$ is a correction at the left end: $0$ if $w$ starts with $a$, $2$ if $w$ starts with a single $b$, and $1$ if $w$ starts with $bb$.  The bound is easy to read when $w$ starts with $a$.  Match each run of $a$'s to a row carrying $a$ at no cost and each run of $b$'s to a midpoint row.  A run of $k$ copies of $b$ costs $k$ there, which is one unit for the row and one for each of its $k-1$ pairs $bb$.  A midpoint row with no run still costs one unit, and $|w|\le2i$ ensures that the rows suffice, for a total of $i+N_{bb}(w)$.  When $w$ starts with $b$, the first query character $a$ is aligned with a $b$ at cost two, and if a second $b$ follows, one of the two units also accounts for that pair.  For $a=0$ and $i=2$, the words $0110$, $10$, and $110$ give $3$, $4$, and $4$. The inequality holds for every warping path.  Each midpoint row costs at least one unit. For each adjacent pair $bb$, the step from one $b$ to the next either adds a cell to a midpoint row, at one unit, or uses a cell in which $a$ is aligned with $b$, at two units, and such a cell accounts for at most two pairs.

To analyze the guard, fix a usable cut $h_i$, so $s_{\le h_i}$ contains both bits. A midpoint cell costs one against either bit (sharing $s_j$ cannot reduce the guard cost), so for $C_i\ge1$
\begin{equation}
 2\dtw(P_{a,i},s)=
 \min_{1\le j\le m}
 \left\{2\dtw(U_{a,i},s_{\le j})+\max\{C_i,m-j\}\right\}.
 \label{eq:intro-dtw-split}
\end{equation}
The cut $j=h_i$ attains the minimum.  A cut $j<h_i$ leaves the guard $h_i-j$ more input characters than it has midpoints, at one unit each, and the probe could take them in its last midpoint row at the same cost.  A cut $j>h_i$ gives the probe a longer prefix with the same left correction and no fewer pairs $bb$, so by \cref{eq:intro-dtw-run} the probe cost does not drop below its value at $h_i$.  At $j=h_i$ equality holds, because $m\le n$ gives $h_i\le2i$.  When $C_i=0$, there is no guard and $h_i=m\le2i$; equality in \cref{eq:intro-dtw-run} applies directly to the whole input.  Thus in both cases,
\begin{equation}
 2\dtw(P_{a,i},s)=C_i+i+N_{bb}(s_{\le h_i})+\eta_a(s_{\le h_i}).
 \label{eq:intro-dtw-profile}
\end{equation}
The formula holds for $a=0$ and for $a=1$.  The correction $\eta_a(s_{\le h_i})$ depends only on $b_0$ and $\ell$.  The decoder thus knows every term except the count, which is the subtraction in the second stage.

\subsection{Related Work}
\label{sec:intro-related}

Beyond the counting bound, Bshouty~\cite{Bshouty2009} gives a Fourier-based $O(n/\log n)$ coin-weighing construction with polynomial-time decoding, and group testing studies the analogous problem for OR measurements~\cite{AldridgeJohnsonScarlett2019}.  For hidden vectors in $\{-k,\ldots,k\}^n$ under an $\ell_p$ distance, Fern\'andez et al.~\cite{FernandezWoodruffYasuda2019} give non-adaptive $O(\min\{n,n\log k/\log n\})$-query recovery for every fixed real $1\le p<\infty$, with a matching lower bound for fixed integer $p$ even for adaptive randomized algorithms that only approximate the vector.  In the language of metric dimension, a non-adaptive recovering query set is a resolving set; Hamming recovery is the metric dimension of Cartesian powers of complete graphs~\cite{JiangPolyanskii2019}.  Ruth and Lladser~\cite{RuthLladser2023} resolve the Levenshtein graph on strings of length at most $n$, where graph distance equals edit distance, using strings with at most two runs, which gives $O(n^2)$ binary queries and an $\Omega(n/\log n)$ lower bound on the metric dimension.  Exact recovery can also fail outright.  For discrete Fr\'echet distance, Hu et al.~\cite{HuEtAl2023} show that input sequences with the same run-collapsed form are indistinguishable even with auxiliary characters, and their queries recover exactly this equivalence class.

In a metric index, a range search with center $x$ discards an object $o$ when $\|\Phi_Q(x)-\Phi_Q(o)\|_\infty$ exceeds the search radius, since this distance between embeddings is a lower bound on $d(x,o)$.  Bustos et al.~\cite{BustosNavarroChavez2003} select anchors that maximize the mean of this lower bound over sampled pairs, and report that maximizing its minimum works worse in practice; see~\cite{ChenEtAl2023Survey} for later selection methods.  A lossless $\Phi_Q$ is the worst-case requirement that this minimum be positive over all pairs of distinct inputs.  Learned embeddings such as BoostMap~\cite{AthitsosEtAl2008} and neural edit-distance embeddings~\cite{CorsoEtAl2021,GuoLiangHou2022,WeiEtAl2024} optimize approximate distances or rankings on data.  Random-anchor methods~\cite{WuEtAl2019,WuEtAl2018} are evaluated by downstream accuracy; random warping series also have kernel-approximation guarantees~\cite{WuEtAl2018}.  These objectives differ from bounding the number of anchors needed for injectivity on every permitted input.  Afrati et al.~\cite{AfratiEtAl2014Anchor} use \emph{anchor points} in a covering sense, where every string lies within a radius of some anchor and a MapReduce similarity join sends each string to nearby anchors; for Hamming joins at even distance, they show that sending each string to the anchors within half that distance plus the radius suffices.

Database privacy has a quantitative theory of reconstruction from query answers.  Dinur and Nissim~\cite{DinurNissim2003} show that if every subset-sum answer on an $n$-bit database is perturbed by $o(\sqrt n)$, an efficient adversary with polynomially many queries reconstructs all but an arbitrarily small constant fraction of the bits; related work audits whether answered queries determine a hidden attribute~\cite{KleinbergPapadimitriouRaghavan2000}, recovers data from the leakage of encrypted nearest-neighbor search~\cite{KornaropoulosEtAl2019}, and crawls hidden databases through a restricted query interface~\cite{ShengEtAl2012}.  Our oracle instead returns exact scalar edit distances or DTW values, each determined by an optimal alignment of the whole input sequence.  Divide-and-conquer alignment also has to find where an optimal alignment is split.  Hirschberg~\cite{Hirschberg1975} and Myers and Miller~\cite{MyersMiller1988} locate where an optimal alignment crosses a middle row by combining forward and backward dynamic-programming score rows, which requires both sequences.

\section{Preliminaries}
\label{sec:preliminaries}

For an alphabet $\Sigma$, let $\Sigma^*$ denote the finite sequences, or \emph{words}, over $\Sigma$, including the empty sequence $\eps$.  We use \emph{word} for any sequence and $s$ for the input.  For $x=x_1\cdots x_m$ of length $|x|=m$ and $0\le r\le m$, write $x_{\le r}=x_1\cdots x_r$ and $x_{>r}=x_{r+1}\cdots x_m$, with $x_{\le0}=x_{>m}=\eps$. For $a\in\Sigma$, let $\#_a(x)$ count the occurrences of $a$ in $x$; $x\subseq y$ means that $x$ is a subsequence of $y$. A \emph{run} is a maximal contiguous block of identical characters.  Its \emph{length} is the number of characters in the block.  A \emph{$b$-run} is a run consisting of the character $b$.

\Cref{tab:notation} collects the notation used in the main text.

\begin{table}[t]
\centering
\small
\caption{Summary of notation.}
\label{tab:notation}
\vspace{2pt}
\renewcommand{\arraystretch}{1.2}
\newcommand{\notationgroup}[1]{%
  \rowcolor{black!7}\multicolumn{4}{@{\hspace{4pt}}l}{\rule{0pt}{2.4ex}\textbf{#1}}\\[1pt]}
\begin{tabularx}{\textwidth}{@{\hspace{4pt}}>{\raggedright\arraybackslash}p{1.75cm}X
  @{\hspace{1.6em}}>{\raggedright\arraybackslash}p{1.75cm}X@{\hspace{4pt}}}
\toprule
\notationgroup{General}
$n$ & public bound on the input length & $m$ & unknown length $|s|$\\
$s$ & unknown input sequence & $\pre{s}{r},\ \suf{s}{r}$ & prefix of length $r$ and the rest of $s$\\
$\Sigma,\ \widehat\Sigma$ & input and query alphabets & $\eps$ & empty sequence\\
$\#_a(x)$ & number of occurrences of $a$ in $x$ & $x\subseq y$ & $x$ is a subsequence of $y$\\
$Q$ & fixed queries $(q_1,\ldots,q_K)$, the anchors & $\Phi_Q(s)$ & answers $(d(q_1,s),\ldots,d(q_K,s))$\\
$\ed$ & edit distance & $\dtw$ & DTW distance\\
\notationgroup{Edit distance \textmd{(Section~\ref*{sec:edit})}}
$\alpha$ & infinite alternating word $0101\cdots$ & $\alpha_{\le t}$ & prefix of $\alpha$ of length $t$\\
$y_t,\ \bar y_t$ & $y_t=\alpha_t$ and $\bar y_t=1-y_t$ & $L$ & query length $2n$\\
$q_{-1},\ q_0$ & constant queries $1^L$ and $0^L$ & $q_t$ & query $\alpha_{\le t}\bar y_t^{\,L-t}$, $1\le t\le 2n$\\
$Z_t$ & answer $\ed(q_t,s)$ & $\pi_i(x)$ & position of $\alpha$ assigned to $x_i$\\
$J_t$ & number of bits assigned in $\alpha_{\le t}$ & $B_t$ & prefix statistic $\#_{y_t}(\pre{s}{J_t})$\\
\notationgroup{Dynamic time warping \textmd{(Section~\ref*{sec:dtw})}}
$\mu$ & auxiliary character $1/2$ & $\sdtw$ & scaled distance $2\dtw$\\
$T_{b,k}$ & query $b\mu^k$ & $R_{b,k}$ & answer $\sdtw(T_{b,k},s)$\\
$U_{a,i}$ & alternating probe $(a\mu)^i$ & $C_i$ & guard length $n-2i$\\
$P_{a,i}$ & query $U_{a,i}\mu^{C_i}$ & $H_{a,i}$ & answer $\sdtw(P_{a,i},s)$\\
$h_i$ & cut $m-C_i$ & $N_{bb}(w)$ & number of adjacent pairs $bb$ in $w$\\
$\eta_a(w)$ & left correction (\ref*{eq:dtw-correction}) & $\Lambda_a(w)$ & $N_{bb}(w)+\eta_a(w)$ with $b=1-a$\\
$b_0,\ \ell$ & first bit of $s$ and length of its first run & $a_0$ & the other bit $1-b_0$\\
\bottomrule
\end{tabularx}
\end{table}

\begin{definition}[Distance-oracle recovery]
\label{def:oracle-recovery}
Let $\Sigma$ be the input alphabet and $\widehat{\Sigma}\supseteq\Sigma$ the query
alphabet.  Given a public length bound $n$, the unknown input sequence is
$s\in\Sigma^*$ with $|s|\le n$; its actual length need not be known.  Following Hu et
al.~\cite{HuEtAl2023}, a \emph{distance oracle} for a dissimilarity $d$ returns $d(q,s)$
for any allowed query $q\in\widehat{\Sigma}^*$.  Characters in
$\widehat{\Sigma}\setminus\Sigma$ are \emph{auxiliary characters}.  A deterministic
\emph{non-adaptive recovery scheme} fixes a family of queries
$Q=(q_1,\ldots,q_K)$ using only public information, submits all queries before
receiving any oracle answer, and reconstructs $s$ from
$(d(q_1,s),\ldots,d(q_K,s))$. Its \emph{query complexity} is $K$, and its
\emph{maximum query length} is $\max_i |q_i|$.
\end{definition}

\begin{definition}[Oracle equivalence]
Two input sequences are \emph{oracle-equivalent} under $d$ if
\begin{equation}
 s\equiv_d s'
 \quad\Longleftrightarrow\quad
 d(q,s)=d(q,s')\ \text{for every allowed query }q.
 \label{eq:oracle-equivalence}
\end{equation}
\end{definition}

Exact recovery is possible only if no two distinct input sequences in the class of possible input sequences are
oracle-equivalent.  Throughout, oracle
outputs are exact; in particular, for fixed finite $p$, the decoder may apply fixed
algebraic transformations such as taking the $p$th power of a $p$-DTW oracle response.

\begin{definition}[Edit distance]
\label{def:edit-distance}
For sequences $x,y\in\Sigma^*$, the \emph{edit distance}, or Levenshtein distance,
$\ed(x,y)$ is the minimum number of insertions, deletions, and substitutions required
to transform $x$ into $y$~\cite{Levenshtein1966}.
\end{definition}

\begin{definition}[Expansion and correspondence]
\label{def:expansion-correspondence}
An \emph{expansion} of a nonempty sequence $x$ is a sequence obtained from $x$ by
replacing each character with one or more consecutive copies of it.  A
\emph{correspondence} between two nonempty sequences $x$ and $y$ is a pair
$(x',y')$ of equal-length expansions of $x$ and $y$.  A \emph{warping path}
is a monotone path in $\{1,\ldots,|x|\}\times\{1,\ldots,|y|\}$ from $(1,1)$ to
$(|x|,|y|)$ with steps
$(1,0)$, $(0,1)$, or $(1,1)$.  Its visited cell $(i,j)$ records the pair
$(x_i,y_j)$.  Every warping path gives a correspondence, and deleting consecutive
duplicate index pairs from any correspondence gives a warping path.  Consequently,
for nonnegative additive cell costs, the same minimum is obtained by ranging over
warping paths.  Cells with a fixed first coordinate $i$ form the $i$th \emph{$x$-row};
when $x$ is a query, we call it the $i$th query row.  Cells with a fixed second
coordinate $j$ form the $j$th \emph{column}.  A step $(0,1)$ is \emph{horizontal},
$(1,0)$ is \emph{vertical}, and $(1,1)$ is \emph{diagonal}.
\end{definition}

\begin{definition}[Dynamic time warping]
\label{def:dtw}
For two nonempty real-valued sequences $x$ and $y$, their \emph{dynamic time warping}
distance is $\dtw(x,y)=\min_{(x',y')}\|x'-y'\|_1$, where the
minimum ranges over all correspondences between $x$ and $y$~\cite{SakoeChiba1978}.
\end{definition}

\begin{definition}[$p$-dynamic time warping]
\label{def:p-dtw}
For fixed $1\le p<\infty$ and two nonempty real-valued sequences $x$ and $y$, their
\emph{$p$-dynamic time warping distance} is
$d_{p\text{-}\mathrm{DTW}}(x,y)=\min_{(x',y')}\|x'-y'\|_p$,
where the minimum ranges over all correspondences between $x$ and $y$. Equivalently,
\begin{equation}
d_{p\text{-}\mathrm{DTW}}(x,y)^p
=
\min_{(x',y')}
\sum_{i=1}^{|x'|} |x'_i-y'_i|^p.
\label{eq:p-dtw}
\end{equation}
Ordinary DTW is the case $p=1$.  This is the finite-$p$ convention used, for example,
by Buchin et al.~\cite{BuchinEtAl2022}.
\end{definition}

\section{Linear Non-Adaptive Recovery from Edit Distance}
\label{sec:edit}

We now prove the following non-adaptive recovery result for the edit distance.

\begin{theorem}
\label{thm:edit-recovery}
For every integer $n\ge1$, there is a deterministic non-adaptive scheme that exactly recovers every $s\in\bits^{\le n}$ using at most $2n+2$ binary edit-distance queries. Every query has length $2n$.
\end{theorem}

For the remainder of this section, fix an input sequence $s\in\bits^{\le n}$ and write $m=|s|$.

\subsection{Query family and recovery algorithm}
\label{sec:edit-query-family}

Let $\alpha=010101\cdots$, indexed from one, so that $\alpha_{\le t}=\alpha_1\cdots\alpha_t$.  We assign the characters of a word, from left to right, to equal characters in this public alternating word.  Each character is assigned the earliest position after the one assigned to its predecessor.  Formally, for $x\in\bits^*$ and $1\le i\le|x|$, define
\begin{equation}
 \pi_0(x)=0,
 \qquad
 \pi_i(x)=\min\{p>\pi_{i-1}(x):\alpha_p=x_i\}.
 \label{eq:edit-greedy-position}
\end{equation}
Thus $\pi_i(x)$ is the position assigned to $x_i$.  The number of characters assigned positions in $\alpha_{\le t}$ is $J_t(x)=\max\{i\in\{0,\ldots,|x|\}:\pi_i(x)\le t\}$. For $t\ge1$, write $y_t=\alpha_t$ and $\bar y_t=1-y_t$.  Define the cumulative count $B_t(x)=\#_{y_t}(\pre{x}{J_t(x)})$ of $y_t$ characters among the first $J_t(x)$ characters. Once the input sequence $s$ is fixed, abbreviate $J_t=J_t(s)$ and $B_t=B_t(s)$.  The base values $B_{-1}=B_0=0$ are definitions used only for the comparisons at $t=1,2$.

Set $L=2n$.  The complete fixed query family is
\begin{equation}
 q_{-1}=1^L,\qquad q_0=0^L,\qquad
 q_t=\alpha_{\le t}\bar y_t^{\,L-t}\quad(1\le t\le2n).
 \label{eq:edit-queries}
\end{equation}
Let $Z_t=\ed(q_t,s)$.  The displayed family has $2n+2$ queries of length $L$ ($2n+1$ distinct, as $q_{2n-1}=q_{2n}$).  The indices $-1$ and $0$ supply the two constant calibration answers used at $t=1,2$; the nonconstant queries have indices $t=1,\ldots,2n$, and each index equals the probe length.\footnote{Indeed, $y_1=0$ and $y_2=1$, so $Z_{-1}=L-\#_1(s)$ and $Z_0=L-\#_0(s)$ are the corresponding answer formulas with $B_{-1}=B_0=0$.  Thus no alternating prefixes with negative indices are needed.}

\begin{example}
\label{ex:edit-running}
Let $s=1101$ and $n=5$, so $L=10$.  The assigned positions are $\pi(s)=(2,4,5,6)$.  The constant answers are $Z_{-1}=7$ and $Z_0=9$; the values indexed by $t$ are shown below.  A nonzero difference emits the public alternating bit $y_t$, producing $1,1,0,1$ in order.  The zero differences after $t=6$ show how the decoder stops without knowing $m=4$ in advance.
\[
\begin{array}{c|rrrrrrrrrr}
t&1&2&3&4&5&6&7&8&9&10\\ \hline
J_t&0&1&1&2&3&4&4&4&4&4\\
B_t&0&1&0&2&1&3&1&3&1&3\\
Z_t&7&8&7&7&6&6&6&6&6&6\\
Z_{t-2}-Z_t&0&1&0&1&1&1&0&0&0&0\\
\text{emitted bit}&\cdot&1&\cdot&1&0&1&\cdot&\cdot&\cdot&\cdot
\end{array}
\]
\end{example}

\begin{algorithm}[H]
\caption{Non-adaptive recovery from edit distance}
\label{alg:edit-recovery}
\begin{algorithmic}[1]
\Input Public bound $n$, the fixed query set
$\mathcal Q_{\mathrm{edit}}=\{q_{-1},q_0,q_1,\ldots,q_{2n}\}$ from
\cref{eq:edit-queries}, and oracle access to $q\mapsto\ed(q,s)$ for
$s\in\bits^{\le n}$
\Output The exact input sequence $s$
\State \label{alg:edit-submit}Submit $\mathcal Q_{\mathrm{edit}}$ as one batch and receive
$Z_{-1},Z_0,Z_1,\ldots,Z_{2n}$
\State $\hat s\gets\eps$
\For{$t=1,\ldots,2n$}\label{alg:edit-loop}
  \If{$Z_{t-2}-Z_t=1$}
    \State Append the public alternating bit $y_t$ to $\hat s$
  \EndIf
\EndFor\label{alg:edit-endloop}
\State \Return $\hat s$
\end{algorithmic}
\end{algorithm}

The recovery algorithm is outlined in \cref{alg:edit-recovery}.  It submits all queries at once (line~\ref{alg:edit-submit}).  Then, for $t=1,\ldots,2n$ in increasing order, it appends $y_t$ to the output whenever $Z_{t-2}-Z_t=1$ (lines~\ref{alg:edit-loop}--\ref{alg:edit-endloop}).

\subsection{Optimality of the cut}
\label{sec:edit-cut}

In this subsection, we prove that splitting the input sequence after its first $J_t$ characters is optimal for every query $q_t$ (\cref{lem:edit-greedy-cut}). We first bound each answer from below by a minimum over cuts of the input sequence (\cref{lem:edit-weighted-reduction}).  This bound combines \cref{lem:edit-concat}, which splits an edit distance at a cut of the second word, with \cref{lem:edit-constant}, which gives the cost of aligning a constant word.  We then show that the cut at $J_t$ achieves this minimum.  Earlier cuts are handled by \cref{lem:edit-earlier-cuts}.  For later cuts, \cref{lem:edit-greedy-position} gives a formula for the assigned positions, from which deleting an input bit shifts later assigned positions by zero or two.  Bounding the resulting increase in $B_t$ by insertion and substitution costs shows that later cuts are no better.  Finally, \cref{lem:edit-guard-covers-suffix} says that the guard of $q_t$ is at least as long as the input suffix after $J_t$, so the cut at $J_t$ attains the lower bound.

\begin{lemma}
\label{lem:edit-concat}
For all finite sequences $x,v,w$, including empty sequences,
\begin{equation}
 \ed(xv,w)=\min_{0\le r\le|w|}
 \{\ed(x,\pre{w}{r})+\ed(v,\suf{w}{r})\}.
 \label{eq:edit-concat}
\end{equation}
\end{lemma}

\begin{proof}[Proof of \cref{lem:edit-concat}]
An edit alignment is a monotone path from $(0,0)$ to $(|xv|,|w|)$.  It passes through a grid vertex $(|x|,r)$ for some $r$.  Splitting there gives alignments for $(x,\pre{w}{r})$ and $(v,\suf{w}{r})$, so every complete path costs at least the corresponding term on the right.  Conversely, concatenating optimal paths for the two terms at $(|x|,r)$ gives a complete alignment with their summed cost.
\end{proof}
\begin{lemma}
\label{lem:edit-constant}
For a character $c$, every word $w$ over an alphabet containing $c$, and every integer $k\ge0$, one has $\ed(c^k,w)\ge k-\#_c(w)$. Equality holds whenever $k\ge|w|$.
\end{lemma}

\begin{proof}[Proof of \cref{lem:edit-constant}]
In any alignment, at most $\#_c(w)$ of the $k$ query characters lie in zero-cost exact matches.  Every other query character is deleted or substituted, proving the lower bound.  If $k\ge|w|$, match every occurrence of $c$, substitute at every other position of $w$, and delete the remaining query characters.  This costs exactly $k-\#_c(w)$.
\end{proof}

\begin{lemma}
\label{lem:edit-guard-covers-suffix}
For every $1\le t\le2n$, one has $L-t\ge m-J_t$.
\end{lemma}

\begin{proof}[Proof of \cref{lem:edit-guard-covers-suffix}]
If $J_t=m$, the claim is immediate.  Otherwise, the definition of $J_t$ gives $t<\pi_{J_t+1}(s)$.  Each assigned-position increment is at most two, hence $\pi_{J_t+1}(s)\le2(J_t+1)$ and therefore $t\le2J_t+1$.  Since $J_t\le m-1$,
\[
 L-t-(m-J_t)
 \ge 2n-m-J_t-1
 \ge 2(n-m)
 \ge0.
\]
\end{proof}

Recall that $J_t$ is the number of input characters assigned to positions in $\alpha_{\le t}$, and $B_t$ counts the $y_t$ characters among them.

\noindent\textbf{Local notation.}
For the rest of this subsection, fix $1\le t\le2n$ and write $y=y_t$, $\bar y=\bar y_t$, $J=J_t$, and $B=B_t$ in the arguments; lemma statements retain the subscripts.

For each cut $r\in\{0,\ldots,m\}$, let $s_{\le r}$ be the length-$r$ input prefix, and define the weighted prefix objective
\begin{equation}
 F_t(r)=\ed(\alpha_{\le t},s_{\le r})+\#_{\bar y}(s_{\le r}).
 \label{eq:edit-objective}
\end{equation}

\begin{lemma}
\label{lem:edit-weighted-reduction}
For every $1\le t\le2n$,
\begin{equation}
 Z_t\ge L-t-\#_{\bar y_t}(s)+\min_{0\le r\le m}F_t(r).
 \label{eq:edit-weighted-reduction}
\end{equation}
\end{lemma}

\begin{proof}[Proof of \cref{lem:edit-weighted-reduction}]
Apply \cref{lem:edit-concat,lem:edit-constant}, the latter with $c=\bar y$, at every competing cut and use $\#_{\bar y}(\suf{s}{r})=\#_{\bar y}(s)-\#_{\bar y}(s_{\le r})$.
\end{proof}

Cuts $r\le J$ follow directly from subsequence counting.

\begin{lemma}[Earlier-cut inequality]
\label{lem:edit-earlier-cuts}
For every $0\le r\le J_t$, one has $F_t(r)\ge F_t(J_t)=t-B_t$.
\end{lemma}

\begin{proof}[Proof of \cref{lem:edit-earlier-cuts}]
Because $r\le J$, the prefix $s_{\le r}$ is a subsequence of $\alpha_{\le t}$.  Deleting the other $t-r$ characters of $\alpha_{\le t}$ gives $\ed(\alpha_{\le t},s_{\le r})\le t-r$, and every alignment has at least $t-r$ query deletions, so $\ed(\alpha_{\le t},s_{\le r})=t-r$.  Hence
\begin{equation}
 F_t(r)=t-r+\#_{\bar y}(s_{\le r})=t-\#_y(s_{\le r})
 \ge t-B=F_t(J).
 \label{eq:edit-easy-cut}
\end{equation}
The final equality uses $\pre{s}{J}\subseq \alpha_{\le t}$.
\end{proof}

For $r>J$, the prefix $s_{\le r}$ is no longer a subsequence of $\alpha_{\le t}$. To analyze an alignment of these two words, we will delete from $s_{\le r}$ every character that is not matched exactly.  The remaining word is a subsequence of $\alpha_{\le t}$, and evaluating $B_t$ on this word counts the exact matches of $y$. We therefore first establish how much $B_t$ can increase when characters are deleted.

\begin{lemma}
\label{lem:edit-greedy-position}
For every nonempty binary word $x$ and $1\le i\le|x|$,
\begin{equation}
 \pi_i(x)=i+\mathbf 1[x_1=1]
 +\sum_{j=2}^{i}\mathbf 1[x_j=x_{j-1}].
 \label{eq:edit-greedy-position-formula}
\end{equation}
\end{lemma}

\begin{proof}[Proof of \cref{lem:edit-greedy-position}]
Because the public alternating word begins with zero, the first match is at position one when $x_1=0$ and at position two when $x_1=1$.  After matching $x_{j-1}$, the next occurrence of $x_j$ is one position later if the bits differ and two positions later if they agree.  Summing the initial position and these increments gives
\[
 1+\mathbf 1[x_1=1]
 +\sum_{j=2}^{i}\bigl(1+\mathbf 1[x_j=x_{j-1}]\bigr),
\]
which is \cref{eq:edit-greedy-position-formula}.
\end{proof}

\begin{lemma}[Deletion stability]
\label{lem:edit-deletion}
Let $z'$ be obtained from a binary word $z$ by deleting one character.  Then
\[
 B_t(z')\le B_t(z)+1\quad\text{if the deleted character is }\bar y_t,
 \qquad
 B_t(z')\le B_t(z)\quad\text{if it is }y_t.
\]
\end{lemma}

\noindent\textbf{Proof idea.}
Deleting one input character shifts every later greedy match left by either zero or two positions.  Parity is therefore preserved, and at most one new $y$ character can cross the threshold at position $t$.

\begin{proof}[Proof of \cref{lem:edit-deletion}]
Suppose that $z_h$ is deleted.  The values $\pi_i(z)$ for $i<h$ do not change.  If $h=|z|$, there is no later corresponding position, so first assume $h<|z|$.  By \cref{eq:edit-greedy-position-formula}, every new character $z'_j=z_{j+1}$ with $j\ge h$ has the same shift as the first character after the deletion.  At the left boundary, that shift is
\begin{equation}
 \pi_{j+1}(z)-\pi_j(z')
 =1+\mathbf 1[z_1=1]+\mathbf 1[z_2=z_1]-\mathbf 1[z_2=1]
 \in\{0,2\}\qquad(h=1).
 \label{eq:edit-left-deletion-shift}
\end{equation}
For $1<h<|z|$, the only altered equality indicators are those adjacent to $z_h$, and
\begin{equation}
 \pi_{j+1}(z)-\pi_j(z')
 =1+\mathbf 1[z_h=z_{h-1}]+\mathbf 1[z_{h+1}=z_h]
  -\mathbf 1[z_{h+1}=z_{h-1}]
 \in\{0,2\}.
 \label{eq:edit-interior-deletion-shift}
\end{equation}
The two displayed membership claims follow by checking the possible binary values.  Thus every later corresponding match shifts left by either zero or two.  This also makes the parity constraint explicit: old and new matches of the same bit have the same parity.

All positions assigned to $y$ have the parity of $t$ and are strictly increasing.  Hence at most one previously uncounted $y$ can enter by position $t$, namely a character formerly at position $t+2$.  If the deleted character is $\bar y$, no counted $y$ is removed, so $B_t(z')\le B_t(z)+1$.  If the deleted character is a $y$ with $\pi_h(z)\le t$, its removal offsets the only possible new entry.  If instead $\pi_h(z)>t$, parity gives $\pi_h(z)\ge t+2$, and every later $y$ has its previous assigned position at least $t+4$; after a shift of at most two it remains beyond $t$.  Thus deleting $y$ gives $B_t(z')\le B_t(z)$.  The same reasoning includes $t=1,2$ and a terminal deletion; deleting the only character leaves $z'=\eps$, with $B_t(z')=0$.
\end{proof}

For an alignment $\mathcal A$ of $\alpha_{\le t}$ with $s_{\le r}$ and $a,b\in\{y,\bar y,-\}$, let $N_{a/b}$ count the aligned pairs with query entry $a$ and input entry $b$, where a dash denotes a gap.  The \emph{exact-match word} $E(\mathcal A)$ is the subsequence of $s_{\le r}$ consisting of the input characters in exact matches, in order. It is a subsequence of both $\alpha_{\le t}$ and $s_{\le r}$.

For example, take $t=3$, so $\alpha_{\le 3}=010$, $y=0$, $\bar y=1$, and $s_{\le r}=0111$.  The alignment
\[
\begin{array}{c|cccc}
\text{query}&0&1&0&-\\
\text{input}&0&1&1&1\\
\text{type}&y/y&\bar y/\bar y&y/\bar y&-/\bar y
\end{array}
\]
has cost two and exact-match word $E=01$, which is a subsequence of both $\alpha_{\le 3}$ and $s_{\le r}$.

\begin{lemma}[Exact-match bound]
\label{lem:edit-exact-match}
For any optimal alignment $\mathcal A$ of $\alpha_{\le t}$ with $s_{\le r}$, where $J_t<r\le m$,
\begin{equation}
 N_{y_t/y_t}\le B_t+N_{-/\bar y_t}+N_{y_t/\bar y_t}.
 \label{eq:edit-exact-match}
\end{equation}
\end{lemma}

\begin{proof}[Proof of \cref{lem:edit-exact-match}]
Fix such an alignment $\mathcal A$ and write $E=E(\mathcal A)$. Let $p_1<\cdots<p_{|E|}\le t$ be the query positions of the exact matches in $\mathcal A$.  These need not be the assigned positions of $E$, but they bound them.  Set $p_0=\pi_0(E)=0$.  If $\pi_{i-1}(E)\le p_{i-1}$, then $p_i$ is a position after $\pi_{i-1}(E)$ carrying the bit $E_i$, so the earliest such position satisfies $\pi_i(E)\le p_i$.  By induction, every assigned position of $E$ is at most $t$.  Hence $J_t(E)=|E|$ and $B_t(E)=\#_y(E)=N_{y/y}$.  Because $r>J$, truncating $s$ after its first $r$ characters does not change the values at index $t$: $J_t(s_{\le r})=J$ and $B_t(s_{\le r})=B$.

Obtain $E$ from $s_{\le r}$ by deleting every input character outside an exact match.  Exactly $N_{-/\bar y}+N_{y/\bar y}$ deleted characters are $\bar y$'s; all other deleted characters are $y$'s in $-/y$ and $\bar y/y$ pairs.  Applying \cref{lem:edit-deletion} one deletion at a time gives
\[
 N_{y/y}=B_t(E)\le B_t(s_{\le r})+N_{-/\bar y}+N_{y/\bar y}.
\]
\end{proof}

\begin{lemma}[Later-cut inequality]
\label{lem:edit-later-cuts}
For every $r>J_t$, one has $F_t(r)\ge F_t(J_t)$.
\end{lemma}

\begin{proof}[Proof of \cref{lem:edit-later-cuts}]
Fix $r>J$ and an optimal alignment $\mathcal A$ of $\alpha_{\le t}$ with $s_{\le r}$. Its pair counts satisfy
\begin{align*}
\ed(\alpha_{\le t},s_{\le r})&=N_{\bar y/-}+N_{y/-}+N_{\bar y/y}+N_{y/\bar y}+N_{-/\bar y}+N_{-/y},\\
\#_{\bar y}(s_{\le r})&=N_{\bar y/\bar y}+N_{y/\bar y}+N_{-/\bar y},\\
t&=N_{y/y}+N_{\bar y/\bar y}+N_{y/\bar y}+N_{\bar y/y}+N_{y/-}+N_{\bar y/-}.
\end{align*}
Substituting these identities into \cref{eq:edit-objective} yields
\[
 F_t(r)-(t-B)=B-N_{y/y}+N_{y/\bar y}+2N_{-/\bar y}+N_{-/y}.
\]
By \cref{lem:edit-exact-match}, this is at least $N_{-/\bar y}+N_{-/y}\ge0$.  Since $F_t(J)=t-B$, the result follows.
\end{proof}

\begin{lemma}
\label{lem:edit-greedy-cut}
For every $n\ge1$, $s\in\bits^{\le n}$, and $1\le t\le2n$, the split after the first $J_t$ input characters is optimal:
\begin{equation}
 \ed(q_t,s)=\ed(\alpha_{\le t},\pre{s}{J_t})
             +\ed(\bar y_t^{\,L-t},\suf{s}{J_t}).
 \label{eq:edit-greedy-cut}
\end{equation}
\end{lemma}

\begin{proof}[Proof of \cref{lem:edit-greedy-cut}]
By \cref{lem:edit-earlier-cuts,lem:edit-later-cuts}, every possible cut has $F_t(r)\ge F_t(J)$.  The lower bound in \cref{eq:edit-weighted-reduction} is therefore $L-t-\#_{\bar y}(s)+F_t(J)$.  By \cref{lem:edit-guard-covers-suffix}, the guard at cut $J$ is at least as long as the remaining input suffix, so equality holds in \cref{lem:edit-constant} with $c=\bar y$.  The split at $J$ attains the same lower bound and is optimal, which gives \cref{eq:edit-greedy-cut}.
\end{proof}

\subsection{Proof of the recovery theorem}

We now prove \cref{thm:edit-recovery}.  \Cref{lem:edit-answer-profile} uses the cut at $J_t$ to express each answer in terms of the count $B_t$.  Since $q_{t-2}$ and $q_t$ share the guard bit $\bar y_t$, the count $\#_{\bar y_t}(s)$ cancels in $Z_{t-2}-Z_t$, and \cref{lem:edit-phase-difference} shows that this difference is one exactly when an input bit is assigned to position $t$. \Cref{lem:edit-coverage} shows that every input bit is assigned a position at most $2n$.

\begin{lemma}[Answer formula]
\label{lem:edit-answer-profile}
For every $1\le t\le2n$,
\begin{equation}
 Z_t=L-\#_{\bar y_t}(s)-B_t.
 \label{eq:edit-answer-profile}
\end{equation}
\end{lemma}

\begin{proof}[Proof of \cref{lem:edit-answer-profile}]
The prefix $\pre{s}{J_t}$ is a subsequence of $\alpha_{\le t}$, so its edit cost is $t-J_t$.  By \cref{lem:edit-guard-covers-suffix}, $L-t\ge m-J_t$, so the constant-word bound in \cref{lem:edit-constant} is an equality for the suffix.  Thus \cref{lem:edit-greedy-cut} gives
\[
\begin{aligned}
 Z_t
 &= (t-J_t)+(L-t)-\#_{\bar y_t}(\suf{s}{J_t})\\
 &= L-\#_{\bar y_t}(s)-\bigl(J_t-\#_{\bar y_t}(\pre{s}{J_t})\bigr)\\
 &= L-\#_{\bar y_t}(s)-B_t.
\end{aligned}
\]
In the last step, $J_t-\#_{\bar y_t}(\pre{s}{J_t})$ counts the occurrences of $y_t$ in $\pre{s}{J_t}$, which is exactly $B_t$.
\end{proof}

\begin{lemma}
\label{lem:edit-phase-difference}
With $Z_{-1}$ and $Z_0$ defined by the two constant queries,
\begin{equation}
 Z_{t-2}-Z_t=B_t-B_{t-2}=J_t-J_{t-1}\in\{0,1\}
 \qquad(1\le t\le2n).
 \label{eq:edit-difference}
\end{equation}
\end{lemma}

\begin{proof}[Proof of \cref{lem:edit-phase-difference}]
For $t\ge3$, positions $t$ and $t-2$ have the same alternating bit and hence the same complementary guard bit.  Their whole-sequence counts in \cref{eq:edit-answer-profile} cancel.  For $t=1,2$, the constant-query identities noted after \cref{eq:edit-queries} give the same formula with the declared base counts.

For $t\ge2$, moving the cutoff from $t-2$ to $t$ adds only positions $t-1$ and $t$. An input character assigned to $t-1$ equals $\alpha_{t-1}=\bar y_t$ and does not change the count of $y_t$; one assigned to $t$ equals $\alpha_t=y_t$ and increases it by one. Since the values $\pi_i(s)$ are strictly increasing, $B_t-B_{t-2}=\mathbf 1[\pi_i(s)=t\text{ for some }i]=J_t-J_{t-1}$.  For $t=1$, the same identity follows directly from $B_{-1}=J_0=0$ and the definition of $\pi_1$. This also proves that the difference lies in $\{0,1\}$.
\end{proof}

\begin{lemma}
\label{lem:edit-coverage}
For every $1\le i\le m$, one has $\pi_i(s)\le2i$.
\end{lemma}

\begin{proof}[Proof of \cref{lem:edit-coverage}]
From any position of the alternating word, the next occurrence of a prescribed bit is one or two positions later.  Induction in \cref{eq:edit-greedy-position} gives $\pi_i(s)\le2i$.
\end{proof}

\begin{proof}[Proof of \cref{thm:edit-recovery}]
All queries are submitted before decoding in \cref{alg:edit-recovery}.  By \cref{lem:edit-phase-difference}, the algorithm appends a bit exactly when $t=\pi_i(s)$ for the next input character $s_i$, and then the appended public bit $y_t=\alpha_t$ equals $s_i$.  By \cref{lem:edit-coverage}, $\pi_i(s)\le2i\le2m\le2n$, so all input characters are appended in order with no omissions or extra emissions.  If $s=\eps$, every answer equals $L$, all differences vanish, and the returned word is empty.  The family in \cref{eq:edit-queries} has $2n+2$ binary queries, all of length $L=2n$.
\end{proof}

\section{Linear Non-Adaptive Recovery from Dynamic Time Warping}
\label{sec:dtw}

In this section, we prove the result for DTW.

\begin{theorem}
\label{thm:dtw-recovery}
For every integer $n\ge1$, there is a deterministic non-adaptive scheme that exactly recovers every nonempty binary input sequence $s\in\bits^m$ of unknown length $1\le m\le n$ using at most
\begin{equation}
 2n+2\left\lfloor\frac n2\right\rfloor\le3n
 \label{eq:dtw-query-count}
\end{equation}
queries.  Every query has length at most $n$, and the only query character outside $\bits$ is the midpoint $\mu=1/2$.
\end{theorem}

For the remainder of this section, fix an input sequence $s=s_1\cdots s_m\in\bits^m$, where $1\le m\le n$, and set $\mu=1/2$.

\subsection{Query family and recovery algorithm}

Throughout this section, write $\sdtw(q,s)=2\dtw(q,s)$. Thus a cell comparing $\mu$ with a bit costs one, a cell comparing two different bits costs two, and a cell comparing two equal bits costs zero.

For $a,b\in\bits$, $0\le k\le n-1$, and $1\le i\le\lfloor n/2\rfloor$, define the queries
\begin{equation}
 T_{b,k}=b\mu^k,
 \qquad
 P_{a,i}=(a\mu)^i\mu^{\,n-2i}.
 \label{eq:dtw-queries}
\end{equation}
Write $R_{b,k}=\sdtw(T_{b,k},s)$ and $H_{a,i}=\sdtw(P_{a,i},s)$ for their scaled answers.  The indexed family contains $2n$ queries $T_{b,k}$ and $2\lfloor n/2\rfloor$ queries $P_{a,i}$.  Each $T_{b,k}$ has length $k+1\le n$, and each $P_{a,i}$ has length $n$.  All are fixed before the input sequence is known.  For $n\ge2$, $P_{a,1}=T_{a,n-1}$ for both $a\in\bits$, so $H_{a,1}=R_{a,n-1}$ and these two queries need to be submitted only once.

For the query $P_{a,i}$, the public tail length $C_i=n-2i$ and the input length $m$ determine the cut $h_i=m-C_i=2i-(n-m)$. Once calibration reveals $m$, the first bit $b_0$, and the length $\ell$ of the first run, set $a_0=1-b_0$ and
\begin{equation}
 e=\begin{cases}2,&\ell=1,\\1,&\ell\ge2.\end{cases}
 \label{eq:dtw-known-correction}
\end{equation}
We call a cut $h_i$ \emph{usable} if $h_i\ge\ell+1$. At a usable cut, $\pre{s}{h_i}$ contains both bits, allowing the answer formula in \cref{prop:dtw-profile} to be applied for both $a=0$ and $a=1$. Let $N_{bb}(w)$ denote the number of adjacent $bb$ pairs in $w$.  At every such cut, the two answers $H_{0,i}$ and $H_{1,i}$ will expose
\begin{equation}
 N_{a_0a_0}(\pre{s}{h_i})=H_{b_0,i}-C_i-i,
 \qquad
 N_{b_0b_0}(\pre{s}{h_i})=H_{a_0,i}-C_i-i-e.
 \label{eq:dtw-decoded-profile}
\end{equation}
The extra $e$ in the second identity is a correction at the left end, since the probe of $P_{a_0,i}$ starts with $a_0$ while $s$ starts with $b_0$. \Cref{prop:dtw-profile} proves these identities. Consecutive cuts $h_i$ differ by two, so the first cut at least $f=\ell+1$, when it exists, is $f$ or $f+1$.  The proof of \cref{thm:dtw-recovery} shows that after the two early returns in the decoder, such a usable cut always exists.

The recovery algorithm is outlined in \cref{alg:dtw-recovery}.  It submits all queries at once (line~\ref{alg:dtw-submit}) and computes $m$, the one-count $m_1$, $b_0$, and $\ell$ from the answers $R_{b,k}$ (lines~\ref{alg:dtw-cal}--\ref{alg:dtw-ell}).  It returns early if the input sequence is constant or if its first opposite bit is the last bit (lines~\ref{alg:dtw-init}--\ref{alg:dtw-early2}).  Otherwise, it computes the prefix statistic $(N_{00},N_{11})$ at every usable cut $h_i$ as above (lines~\ref{alg:dtw-usable}--\ref{alg:dtw-stat}). If the first usable cut is $f+1$, it appends the bit at position $f+1$, read off from the prefix statistic at that cut (lines~\ref{alg:dtw-base}--\ref{alg:dtw-firstend}).  At each later usable cut, it appends the unique two-bit block whose entry in \cref{eq:dtw-increment-table}, in the row of the current last bit, equals the change in the prefix statistic (lines~\ref{alg:dtw-prev}--\ref{alg:dtw-endloop}).  Finally, it appends any last bit via $m_1$ (lines~\ref{alg:dtw-last}--\ref{alg:dtw-lastend}).

\begin{algorithm}[!t]
\caption{Non-adaptive recovery from DTW}
\label{alg:dtw-recovery}
\begin{algorithmic}[1]
\Input Public bound $n$, the fixed query set
$\mathcal Q_{\mathrm{DTW}}=\{T_{b,k}\}_{b,k}\cup\{P_{a,i}\}_{a,i}$ from
\cref{eq:dtw-queries}, and oracle access to $q\mapsto\sdtw(q,s)$ for a nonempty
$s\in\bits^{\le n}$
\Output The exact input sequence $s$
\State \label{alg:dtw-submit}Submit the distinct members of $\mathcal Q_{\mathrm{DTW}}$ as one batch and receive
all $R_{b,k}$ and $H_{a,i}$ (with $H_{a,1}=R_{a,n-1}$ when $n\ge2$)
\State \label{alg:dtw-cal}$m_1\gets R_{0,0}/2$, $m_0\gets R_{1,0}/2$, and $m\gets m_0+m_1$
\State Let $b_0$ be the unique $b\in\bits$ with $R_{b,n-1}=n-1$
\State $k_0\gets\min\{k:R_{b_0,k}=k\}$ and $\ell\gets m-k_0$\label{alg:dtw-ell}
\State \label{alg:dtw-init}$\hat s\gets b_0^\ell$
\If{$|\hat s|=m$} \State \Return $\hat s$ \Comment{constant input sequence; no $H_{a,i}$ is used} \EndIf
\State $a_0\gets1-b_0$; append $a_0$ to $\hat s$; set $f\gets \ell+1$
\If{$|\hat s|=m$} \State \Return $\hat s$ \Comment{the first opposite bit is terminal} \EndIf\label{alg:dtw-early2}
\State \label{alg:dtw-usable}$\mathcal I\gets\{i\in\{1,\ldots,\lfloor n/2\rfloor\}:h_i\ge f\}$
\State $i_0\gets\min\mathcal I$ and compute every prefix statistic $V_i=(N_{00},N_{11})(\pre{s}{h_i})$
for $i\in\mathcal I$ using \cref{eq:dtw-decoded-profile}\label{alg:dtw-stat}
\State \label{alg:dtw-base}$V^{\mathrm{base}}\gets(N_{00},N_{11})(b_0^\ell a_0)$
\If{$h_{i_0}=f+1$}
  \If{the $a_0a_0$ component of $V_{i_0}-V^{\mathrm{base}}$ equals $1$}
    \State Append $a_0$ to $\hat s$
  \Else
    \State Append $b_0$ to $\hat s$
  \EndIf
\EndIf\label{alg:dtw-firstend}
\State \label{alg:dtw-prev}$V^{\mathrm{prev}}\gets V_{i_0}$ and $z\gets$ the last bit of $\hat s$
\For{successive $i\in\mathcal I$ after $i_0$, in increasing order}
  \State Use row $z$ of \cref{eq:dtw-increment-table} to find the unique block $xy$
  whose entry is $V_i-V^{\mathrm{prev}}$
  \State Append $xy$ to $\hat s$; set $z\gets y$ and $V^{\mathrm{prev}}\gets V_i$
\EndFor\label{alg:dtw-endloop}
\If{$|\hat s|<m$}\label{alg:dtw-last} \Comment{reached only for odd $n$; exactly the last bit remains}
  \If{$\#_1(\hat s)<m_1$} \State Append $1$ to $\hat s$ \Else \State Append $0$ to $\hat s$ \EndIf
\EndIf\label{alg:dtw-lastend}
\State \Return $\hat s$
\end{algorithmic}
\end{algorithm}

All branching in \cref{alg:dtw-recovery} occurs only after the fixed query batch has returned, so the procedure remains non-adaptive.

\begin{example}
\label{ex:dtw-running}
Let $s=00110$ and $n=6$.  The answers $R_{0,0}=4$ and $R_{1,0}=6$ give $m=5$.  The answers $R_{b,k}$ identify the first run as $0^2$, so the decoder initializes $\hat s=001$, $f=3$, and the correction for $a=1$ is $e=1$.  The usable cuts and returned prefix statistics are
\[
\begin{array}{c|ccccc}
i&C_i&h_i&H_{0,i}&H_{1,i}&
(N_{00},N_{11})(s_{\le h_i})\\ \hline
2&2&3&4&6&(1,0)\\
3&0&5&4&5&(1,1)
\end{array}
\]
The increment is $(0,1)$.  Since the known prefix ends in $z=1$, the $z=1$ row of \cref{eq:dtw-increment-table} identifies the next block as $10$, recovering $00110$. For the same input sequence with public bound $n=5$, the first usable cut is $h_2=4=f+1$; its prefix statistic first appends another $1$, and the calibrated character counts determine the final $0$.  Thus the same example also exhibits the odd-terminal branch.
\end{example}

\subsection{Calibration from the queries $T_{b,k}$}

\begin{lemma}
\label{lem:dtw-threshold}
Let $s\in\bits^m$ start with a run $b^\ell$, where $1\le\ell\le m$.  For every $0\le k\le n-1$,
\begin{equation}
 R_{b,k}=k\quad\Longleftrightarrow\quad k\ge m-\ell.
 \label{eq:dtw-threshold}
\end{equation}
For the other bit $1-b$, one has $R_{1-b,k}>k$ for every $k$.
\end{lemma}

\begin{proof}
Every midpoint row has a visited cell and costs at least one.  If the first query character is $1-b$, the forced cell $(1,1)$ costs two in addition to these $k$ units, proving the last statement.

Now let the first query character be $b$.  If $k\ge m-\ell$, its row can traverse the first run at zero cost. The remaining $m-\ell$ input columns and $k$ midpoint rows admit a monotone path with $\max\{k,m-\ell\}=k$ cells, each of cost one.  When $m=\ell$, stack the midpoint rows at the last input column.  Together with the universal lower bound of one per midpoint row, this gives cost $k$.

Conversely, suppose $k<m-\ell$.  If a midpoint row visits at least two cells, the midpoint rows already cost at least $k+1$.  Otherwise they introduce at most $k$ input columns, so the first row, which carries $b$, reaches a column after the first run and pays a mismatch cost of two in addition to the $k$ midpoint units.  These cases are exhaustive according to whether a midpoint row is horizontal, and both give cost greater than $k$.
\end{proof}
The queries $T_{0,0}=0$ and $T_{1,0}=1$ satisfy $R_{0,0}=2\#_1(s)$ and $R_{1,0}=2\#_0(s)$. Their sum gives $2m$, and each answer gives one character count.  At $k=n-1$, the equality $R_{b,k}=k$ holds exactly for $b=b_0=s_1$.  For $b=b_0$, the least satisfying threshold is $m-\ell$.  Thus the first five decoding lines of \cref{alg:dtw-recovery} use only returned answers and recover $m$, both counts, $b_0$, and $\ell$.  They determine the whole input sequence when it is constant and determine the prefix $b_0^\ell a_0$ otherwise.\footnote{For $n=1$, the query family is just $T_{0,0}=0$ and $T_{1,0}=1$, whose answers identify the one-character input sequence.  More generally, calibration needs no answer $H_{a,i}$ for a constant input sequence or when the first opposite bit is terminal.}

\subsection{The alternating-run identity}

The query prefix $U_{a,i}=(a\mu)^i$ alternates the bit $a$ with the midpoint, so its odd rows carry $a$ and its even rows carry $\mu$. Fix $a\in\bits$ and set $b=1-a$. For a binary word $w$ containing $a$, the left boundary contributes the correction
\begin{equation}
 \eta_a(w)=
 \begin{cases}
  0,&w_1=a,\\
  2,&w\text{ begins with a one-character }b\text{-run},\\
  1,&w\text{ begins with a }b\text{-run of length at least two},
 \end{cases}
 \qquad
 \Lambda_a(w)=N_{bb}(w)+\eta_a(w).
 \label{eq:dtw-correction}
\end{equation}

\begin{lemma}
\label{lem:dtw-row-budget}
Let $w$ be a nonempty binary word containing $a$, and let $\nu$ be its number of maximal runs.  Assign ordinary $a$-runs to successive odd query rows and ordinary $b$-runs to successive even query rows.  At the left boundary, merge a leading singleton $b$-run and the following $a$-run into row~$1$, while a leading $b$-run of length at least two uses rows~$1$ and $2$.  The resulting skeleton uses
\begin{equation}
 \kappa(w)=
 \begin{cases}
 \nu,&w_1=a,\\
 \nu-1,&w\text{ begins with a singleton }b\text{-run},\\
 \nu+1,&w\text{ begins with a }b\text{-run of length at least two}
 \end{cases}
 \quad\text{rows, and}\quad \kappa(w)\le |w|.
 \label{eq:dtw-row-budget}
\end{equation}
The skeleton's last used row is odd when $w$ ends in $a$ and even when it ends in $b$.
\end{lemma}

\begin{proof}
When $w$ starts with $a$, one row per run gives $\nu\le|w|$.  A leading singleton $b$-run shares row~1 with the next run, saving one row.  A leading $b$-run of length at least two uses two rows before the remaining $\nu-1$ runs, hence $\nu+1$ rows; its first run contributes at least two input characters and every other run contributes at least one, so $|w|\ge2+(\nu-1)=\nu+1$.  Because $w$ contains $a$, both leading-$b$ cases have a following $a$-run.  The assignments alternate odd rows and midpoint rows after the stated boundary adjustment, which gives the terminal parity claim.
\end{proof}

\begin{lemma}
\label{lem:alternating-run}
For every $i\ge1$, $a\in\bits$, and nonempty binary word $w$ containing $a$, with no restriction on $|w|$, one has $\sdtw(U_{a,i},w)\ge i+\Lambda_a(w)$.  If additionally $|w|\le2i$, then equality holds.
\end{lemma}

\begin{proof}[Proof of the lower bound]
Consider an arbitrary path.  The input columns visited in query row $\theta$ form a nonempty interval $I_\theta$.  Odd rows carry $a$ and even rows carry $\mu$, so the scaled cost is
\begin{equation}
 \sum_{\theta\text{ even}}|I_\theta|
 +2\sum_{\theta\text{ odd}}|\{j\in I_\theta:w_j=b\}|
 =i+\sum_{\theta\text{ even}}(|I_\theta|-1)
 +2\sum_{\theta\text{ odd}}|\{j\in I_\theta:w_j=b\}|.
 \label{eq:dtw-residual-cost}
\end{equation}
Reserve one base unit for each of the $i$ midpoint rows.  The residual units consist of one per extra horizontal midpoint cell and two per mismatch cell, which compares $a$ in an odd row with $b$ in the input.

For every pair $w_jw_{j+1}=bb$ (a \emph{$bb$ edge}), monotonicity gives one path step that advances from column $j$ to column $j+1$.  Charge one residual unit according to that step.  A horizontal midpoint step charges its arrival cell; a horizontal step in an odd row charges its departure mismatch; a diagonal step into an odd row charges its arrival mismatch; and a diagonal step into a midpoint row charges its departure mismatch in the preceding odd row.  These four cases are shown in \cref{fig:dtw-charging-cases}.  They are exhaustive because every input-advancing step is horizontal or diagonal and arrives in a midpoint row or an odd row.  Charged midpoint arrivals are distinct.  A mismatch cell can be charged only by the edge immediately to its left or right, so its two units receive at most two charges.  The residual cost therefore pays for every $bb$ edge.

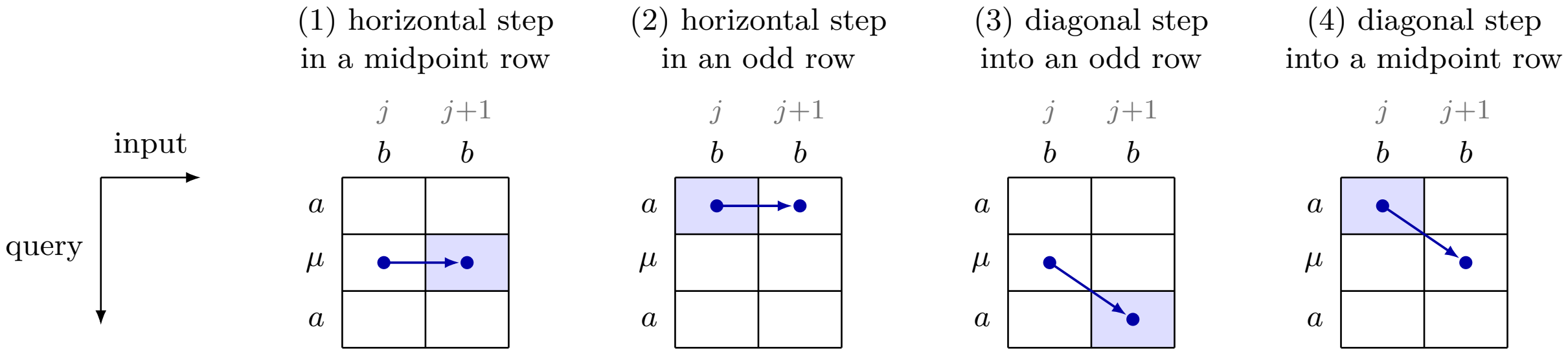
\begin{figure}[t]
\centering
\newcommand{\chargepanel}[8]{%
  \begin{scope}[shift={(#1,0)}]
    \fill[blue!13] (#7-1,-#8+1) rectangle (#7,-#8);
    \foreach \gx in {0,1,2} \draw[line width=0.5pt] (\gx,0) -- (\gx,-3);
    \foreach \gy in {0,1,2,3} \draw[line width=0.5pt] (0,-\gy) -- (2,-\gy);
    \foreach \r/\s in {1/a,2/\mu,3/a} \node[anchor=east] at (-0.05,-\r+0.5) {$\s$};
    \node at (0.5,0.45) {$b$};
    \node at (1.5,0.45) {$b$};
    \node[text=black!55,font=\scriptsize] at (0.5,1.15) {$j$};
    \node[text=black!55,font=\scriptsize] at (1.5,1.15) {$j{+}1$};
    \node[align=center,anchor=south] at (1,1.5) {#2};
    \draw[charge] (#3-0.5,-#4+0.5) -- (#5-0.5,-#6+0.5);
    \fill[blue!65!black] (#3-0.5,-#4+0.5) circle (1.9pt);
    \fill[blue!65!black] (#5-0.5,-#6+0.5) circle (1.9pt);
  \end{scope}}
\begin{tikzpicture}[
  x=0.85cm,y=0.58cm,
  every node/.style={font=\footnotesize},
  charge/.style={-{Latex[length=1.5mm]},line width=0.7pt,blue!65!black,shorten >=2.2pt},
]
  \draw[-{Latex[length=1.5mm]},line width=0.5pt] (-2.9,0) -- (-1.7,0);
  \node[anchor=south] at (-2.3,0.1) {input};
  \draw[-{Latex[length=1.5mm]},line width=0.5pt] (-2.9,0) -- (-2.9,-2.6);
  \node[anchor=east] at (-2.95,-1.3) {query};
  \chargepanel{0}{(1) horizontal step\strut\\in a midpoint row\strut}{1}{2}{2}{2}{2}{2}
  \chargepanel{4}{(2) horizontal step\strut\\in an odd row\strut}{1}{1}{2}{1}{1}{1}
  \chargepanel{8}{(3) diagonal step\strut\\into an odd row\strut}{1}{2}{2}{3}{2}{3}
  \chargepanel{12}{(4) diagonal step\strut\\into a midpoint row\strut}{1}{1}{2}{2}{1}{1}
\end{tikzpicture}
\caption{The four charges for an edge $w_jw_{j+1}=bb$.  The arrow is the path step from column $j$ to column $j+1$, and blue shading marks the cell that supplies the residual unit specified in the proof.}
\label{fig:dtw-charging-cases}
\end{figure}

If $w$ begins with $b$, the forced mismatch $(1,1)$ has two residual units.  A leading one-character $b$-run has no incident $bb$ edge and leaves both units.  A longer leading $b$-run can charge that cell only for its first $bb$ edge, so at most one of its two units is charged and at least one remains.  These cases guarantee the additional cost $\eta_a(w)$ beyond the $i$ midpoint units and the $N_{bb}(w)$ charges. This proves the lower bound for arbitrary $|w|$.
\end{proof}

\begin{proof}[Proof of attainment in \cref{lem:alternating-run}]
Write
\[
 w=c_1^{\ell_1}c_2^{\ell_2}\cdots c_\nu^{\ell_\nu},
 \qquad c_j\ne c_{j+1},\quad \ell_j\ge1,
\]
for the run decomposition.  We first construct the skeleton of \cref{lem:dtw-row-budget}; every transition between two assigned run rows is diagonal, and every transition inside an assigned run row is horizontal.

If $c_1=a$, assign run $j$ to row $j$.  Thus an $a$-run occupies an odd row and the following $b$-run occupies the next even midpoint row.  Enter the first character of each new run diagonally and traverse its remaining characters horizontally.  Every $a$-run costs zero.  A $b$-run of length $\ell_j$ has exactly $\ell_j$ visited midpoint cells and costs
\begin{equation}
 \ell_j=1+(\ell_j-1),
 \label{eq:dtw-ordinary-b-run-cost}
\end{equation}
one base unit for its midpoint row plus one unit for each internal $bb$ edge.

Suppose next that $c_1=b$ and $\ell_1=1$.  The forced starting cell $(1,1)$ is an $a$--$b$ mismatch of cost two.  Continue horizontally in row~1 through the entire following $a$-run, at zero additional cost.  For each $j\ge3$, assign run $j$ to row $j-1$, enter it diagonally, and traverse it horizontally.  Thus the leading singleton contributes exactly $\eta_a(w)=2$, and every later $b$-run has the ordinary cost in \cref{eq:dtw-ordinary-b-run-cost}.

Finally, suppose $c_1=b$ and $\ell_1\ge2$.  Put the first input character in row~1, paying two, move diagonally to row~2 and input column~2, and traverse the remaining $\ell_1-1$ characters horizontally in row~2.  For $j\ge2$, assign run $j$ to row $j+1$ and use the same diagonal/horizontal transitions.  The leading run costs
\begin{equation}
 2+(\ell_1-1)=1+(\ell_1-1)+1,
 \label{eq:dtw-leading-b-run-cost}
\end{equation}
which is one midpoint base, its $\ell_1-1$ internal $bb$ edges, and $\eta_a(w)=1$.  All later runs again have their ordinary costs.

By \cref{lem:dtw-row-budget} and $|w|\le2i$, each skeleton fits within the $2i$ query rows.  We must now complete the path to $(2i,|w|)$ so that each unused midpoint row contributes only its base unit and each unused odd row costs zero.  If $c_\nu=a$, after reaching the last input character move vertically through every remaining query row.  Each unused midpoint row contributes one base unit and each unused odd row costs zero, and the path ends at $(2i,|w|)$.

If $c_\nu=b$, extending vertically at the last input column would make each remaining odd row pay a mismatch cost of two.  Instead, stop the skeleton at the last character of run $\nu-1$, which is an $a$-run in an odd row.  Move vertically there through complete pairs of a midpoint row and an odd row until row $2i-1$, then enter the first character of the terminal $b$-run diagonally in row $2i$ and traverse that run horizontally.  The row-budget lemma ensures that the original terminal midpoint row was at most $2i$, so this insertion of unused pairs is possible.  The stacked midpoint rows contribute only their base units, the stacked odd rows cost zero, and the terminal run contributes its midpoint base and internal $bb$ edges.  This path also ends at $(2i,|w|)$.

Across all cases, every one of the $i$ midpoint rows contributes its base unit, every $bb$ edge contributes one further unit, and the left boundary contributes $\eta_a(w)$.  The path cost is therefore $i+N_{bb}(w)+\eta_a(w)$, matching the lower bound.
\end{proof}

The attaining-path construction uses the row budget $|w|\le2i$.

\subsection{Neutral tails and prefix localization}

\begin{lemma}
\label{lem:neutral-split}
For every nonempty query word $u$, binary input sequence $s\in\bits^m$, and guard length $C\ge1$,
\begin{equation}
 \sdtw(u\mu^C,s)=
 \min_{1\le j\le m}\{\sdtw(u,\pre{s}{j})+\max\{C,m-j\}\}.
 \label{eq:dtw-neutral-split}
\end{equation}
\end{lemma}

\begin{proof}
For an upper bound, take an optimal path for $u$ against $\pre{s}{j}$.  If $j<m$, enter the midpoint tail diagonally at input column $j+1$; if $j=m$, stack the tail at the last column.  The all-midpoint part has $\max\{C,m-j\}$ cells of scaled cost one.

For a lower bound, split a complete path when it first enters the midpoint tail.  A diagonal entry into column $j+1\ge2$ gives cost at least
\[
 \sdtw(u,\pre{s}{j})+\max\{C,m-j\},
\]
which is the term for cut $j$.  A vertical entry at column $j$ gives cost at least
\[
 \sdtw(u,\pre{s}{j})+\max\{C,m-j+1\}
 \ge\sdtw(u,\pre{s}{j})+\max\{C,m-j\},
\]
which lower-bounds the term for cut $j$.  These are the two possible first-entry types, so every path yields a term in the displayed minimum.
\end{proof}

Every cell comparing $\mu$ with a bit costs one, so the term $\max\{C,m-j\}$ ignores the bits of $\suf{s}{j}$.  When $C_i=0$, the alternating-run equality applies directly.

\begin{proposition}[Answer formula for $P_{a,i}$]
\label{prop:dtw-profile}
Fix $a\in\bits$ and $1\le i\le\lfloor n/2\rfloor$, and put $b=1-a$.  If $h_i\ge1$ and $\pre{s}{h_i}$ contains $a$, then
\begin{equation}
 H_{a,i}=C_i+i+N_{bb}(\pre{s}{h_i})+\eta_a(\pre{s}{h_i}).
 \label{eq:dtw-exact-profile}
\end{equation}
\end{proposition}

\begin{proof}
Write $U=U_{a,i}$, $C=C_i$, $h=h_i$, and $w=\pre{s}{h}$.  Since $m\le n$, we have $h\le2i$, which is exactly the length condition needed for the attaining path in \cref{lem:alternating-run}.  If $C=0$, then $h=m$ and \cref{eq:dtw-exact-profile} is the alternating-run equality.

Assume $C\ge1$.  Since $m=C+h$, \cref{lem:neutral-split} rewrites the answer as
\begin{equation}
 C+\min_{1\le j\le m}
 \{\sdtw(U,\pre{s}{j})+(h-j)_+\}.
 \label{eq:dtw-localization-min}
\end{equation}
At $j=h$, the attaining path gives inner value $i+\Lambda_a(w)$.  For $j<h$, append $h-j$ horizontal cells in the final midpoint row to any path against $\pre{s}{j}$.  Each cell costs one, so
\[
 \sdtw(U,w)\le\sdtw(U,\pre{s}{j})+h-j.
\]
For $j>h$, the longer prefix has the same left correction as $w$: $w$ already contains $a$, so any initial $b$-run has ended.  Extending the prefix also cannot remove any $bb$ pairs. The unrestricted charging lower bound gives $\sdtw(U,\pre{s}{j})\ge i+\Lambda_a(w)$.  These cases exhaust $j<h$, $j=h$, and $j>h$, so $h$ attains the minimum and proves the formula.
\end{proof}

\subsection{Reconstruction from consecutive prefix statistics}

Assume $\ell\le m-2$ (else calibration determines $s$).  Calibration gives the first bit $b_0$, the length $\ell$ of the first run, and the first occurrence $f=\ell+1$ of $a_0=1-b_0$.  At every sampled cut $h_i\ge f$, both characters have appeared, so \cref{prop:dtw-profile} applies with $a=b_0$ and with $a=a_0$.  For $a=b_0$ the left correction is zero, and the answer exposes $N_{a_0a_0}$.  For $a=a_0$ the answer exposes $N_{b_0b_0}$ after subtracting the correction $e$ in \cref{eq:dtw-known-correction}.  This proves \cref{eq:dtw-decoded-profile}.

Since the last cut is $\ge m-1\ge f$, the first usable cut is $f$ or $f+1$.  At $f$, the prefix $b_0^\ell a_0$ is already known, so its adjacent-equal counts need no earlier answer $H_{a,i}$.  At $f+1$, compare the exposed prefix statistic with this known baseline.  The one new bit is $a_0$ exactly when the $a_0a_0$ count increases; otherwise it is $b_0$.  Thus initialization uses only calibrated characters and returned prefix statistics.

After initialization, let $z$ be the final recovered bit and let the next sampled cut add $xy$.  The new edges are $zx$ and $xy$, giving the complete table
\begin{equation}
\begin{array}{c|cccc}
z & xy=00 & xy=01 & xy=10 & xy=11\\
\hline
0 &(2,0)&(1,0)&(0,0)&(0,1)\\
1 &(1,0)&(0,0)&(0,1)&(0,2)
\end{array}
\qquad\text{for }(\delta N_{00},\delta N_{11}).
\label{eq:dtw-increment-table}
\end{equation}
For each fixed state $z$, the four vectors are distinct.\footnote{Each entry counts the two new edges $zx$ and $xy$; for example, $z=0,xy=11$ gives $(0,1)$.  The vector $(0,0)$ has different meanings across the two rows, but this is harmless because $z$ is already known.}  Consecutive prefix statistics therefore identify the unique next two-bit block, even though the decoding proceeds after the entire non-adaptive query batch has returned.

\subsection{Proof of the recovery theorem}

\begin{proof}[Proof of \cref{thm:dtw-recovery}]
The identities for $R_{b,k}$ recover $m$, both character counts, $b_0$, and $\ell$.  They settle a constant input sequence.  Otherwise the decoder knows $b_0^\ell a_0$.  If the first opposite bit is terminal, this prefix is already the complete input sequence and no $H_{a,i}$ is used.

Suppose a suffix remains.  The usable index set in \cref{alg:dtw-recovery} is nonempty: when $n$ is even its largest cut is $m$, and when $n$ is odd its largest cut is $m-1$; in the latter case a remaining suffix implies $f\le m-1$.  The first usable cut is at most $f+1$, as the cuts step by two from $h_1=2-(n-m)\le 2\le f$.  The initialization rule therefore reaches it, and the injective table reconstructs each successive two-bit block.

At $i=\lfloor n/2\rfloor$, the largest cut is
\[
 h_i=\begin{cases}m,&n\text{ is even},\\m-1,&n\text{ is odd}.
 \end{cases}
\]
Thus even $n$ yields the complete input sequence.  For odd $n$, either calibration already settled the input sequence or exactly its last bit remains; the total one-count $m_1$ from the answer $R_{0,0}$ determines that bit.\footnote{Append $1$ exactly when the recovered prefix contains fewer than $m_1$ ones; otherwise append $0$.  The zero-count gives the equivalent test.} This includes $m=1$ and $n=1$, as well as every case that needs no $H_{a,i}$.  Every branch in \cref{alg:dtw-recovery} uses only public parameters or quantities previously recovered from the answers, while all queries were submitted at line~1. Finally, \cref{eq:dtw-queries} gives at most the count in \cref{eq:dtw-query-count} and maximum length $n$.
\end{proof}

\section{Latent Decomposability and Probe--Guard Localization}
\label{sec:latent}

The edit-distance and DTW proofs use different queries and decoders, but both split the distance at a query boundary.  The corresponding cut is not fixed in advance: it is chosen by the optimum.  We call this common property latent decomposability.

\subsection{Latent decomposability}

We first state the two cut identities that the definition abstracts.  Split a query as $q=u\mid v$ with $u$ and $v$ nonempty, and let $s=s_1\cdots s_m$ be the input sequence.  An edit alignment of $uv$ with $s$ splits at the query boundary into an alignment of $u$ with an input prefix and an alignment of $v$ with the remaining suffix.  Hence
\begin{equation}
 \ed(uv,s)=\min_{0\le r\le m}\bigl\{\ed(u,s_{\le r})+\ed(v,s_{>r})\bigr\}.
 \label{eq:latent-edit}
\end{equation}
A warping path enters the first row of $v$ in one of two ways.  It moves diagonally to a new input character, or it moves vertically and stays on the input character $s_r$ that it has just used.  In the second case $s_r$ is compared with characters of both $u$ and $v$.  Hence
\begin{equation}
 \begin{aligned}
 \dtw(uv,s)=\min\Bigl\{
 &\min_{1\le r<m}\bigl[\dtw(u,s_{\le r})+\dtw(v,s_{>r})\bigr],\\
 &\min_{1\le r\le m}\bigl[\dtw(u,s_{\le r})+\dtw(v,s_rs_{>r})\bigr]\Bigr\}.
 \end{aligned}
 \label{eq:latent-dtw}
\end{equation}
In both identities the two parts communicate only through the cut $r$ and a constant amount of further information.  For edit distance there is none.  For DTW it is the way the path crosses the boundary, together with the one shared character.

\begin{definition}[Latent decomposability]
\label{def:sld}
A dissimilarity $d$ is \emph{latently decomposable} if there are a constant $\lambda$ and a finite set $\mathcal T$ of \emph{crossing types} for which the following holds.  For every nonempty query split $q=u\mid v$ and input sequence $s=s_1\cdots s_m$ in the domain of $d$, a \emph{crossing} is a pair $(r,\beta)$ that describes where and how a comparison passes from $u$ to $v$.  The cut $r\in\{0,\ldots,m\}$ says where.  The \emph{boundary record} $\beta=(\tau,w)$ says how: $\tau\in\mathcal T$ specifies an ordered list of at most $\lambda$ positions within distance $\lambda$ of $|u|$ in $q$ or $r$ in $s$, whose characters form $w=w(u,v,s,r,\tau)$ when all exist. There are prefix and suffix cost functions with values in $[0,\infty]$ such that
\begin{equation}
 d(uv,s)=\min_{0\le r\le m,\,\tau\in\mathcal T}
 \left\{D^{\mathrm{pre}}_\beta(u,s_{\le r})
       +D^{\mathrm{suf}}_\beta(v,s_{>r})\right\},
 \label{eq:cut-decomposition}
\end{equation}
where $\beta=(\tau,w(u,v,s,r,\tau))$.  The first term depends only on $u$, $s_{\le r}$, and $\beta$, the second only on $v$, $s_{>r}$, and $\beta$, and invalid or unrealized crossings have cost $+\infty$.
\end{definition}

The cut $r$ may range over the whole input sequence, but the record passed across it has constant size.  The decomposition is \emph{latent} because the minimizing cut is part of the hidden optimum, rather than a fixed coordinatewise split.

\begin{proposition}
\label{prop:latent-examples}
Edit distance and DTW are latently decomposable.
\end{proposition}

\begin{proof}
For edit distance, \cref{eq:latent-edit} is \cref{eq:cut-decomposition} with a single type and an empty word $w$.  To prove it, note that an edit-grid path passes through the grid vertex $(|u|,r)$ for some input coordinate $r$.  Splitting the path there divides its cost into an alignment of $u$ with $s_{\le r}$ and one of $v$ with $s_{>r}$.  Conversely, any two such alignments concatenate.  Splits with an empty query prefix or suffix use the corresponding crossing at $r=0$ or $r=m$.

For DTW, \cref{eq:latent-dtw} is \cref{eq:cut-decomposition} with $\lambda=1$ and two types. The diagonal type has an empty word.  The vertical type has $w=s_r$, and its suffix cost is $\dtw(v,ws_{>r})$.  To prove \cref{eq:latent-dtw}, split a warping path when it first enters the first row of $v$, and let $r$ be the input column of the last cell in the last row of $u$.  The part before the split is a warping path for $u$ and $s_{\le r}$. After a diagonal step the rest is a warping path for $v$ and $s_{>r}$, which requires $r<m$.  After a vertical step the rest starts in column $r$ and is a warping path for $v$ and $s_rs_{>r}$.  Conversely, two such paths concatenate.
\end{proof}

\subsection{Probe--guard localization}
\label{sec:probe-guard}

Write $q=uv$, where $u$ is the probe and $v$ is the guard; for each crossing $(r,\beta)$ induced by $(r,\tau)$, set $\mathcal P_u(r,\beta)=D^{\mathrm{pre}}_\beta(u,s_{\le r})$ and $\mathcal G_v(r,\beta)=D^{\mathrm{suf}}_\beta(v,s_{>r})$.

\begin{lemma}[Guard localization]
\label{lem:guard-localization}
Suppose $\mathcal G_v(r,\beta)\ge \underline{\mathcal G}_v(r,\beta)$ for every crossing $(r,\beta)$.  If a crossing $(h,\beta_h)$ minimizes
\begin{equation}
 \mathcal P_u(r,\beta)+\underline{\mathcal G}_v(r,\beta)
 \label{eq:guard-lower-objective}
\end{equation}
and the guard bound is attained there, $\mathcal G_v(h,\beta_h)=\underline{\mathcal G}_v(h,\beta_h)$, then $(h,\beta_h)$ attains the original cut minimum and
\begin{equation}
 d(uv,s)=\mathcal P_u(h,\beta_h)+\underline{\mathcal G}_v(h,\beta_h).
 \label{eq:guard-localized-answer}
\end{equation}
\end{lemma}

\begin{proof}
Replacing every guard cost by its lower bound gives $d(uv,s)\ge\min_{r,\beta}\{\mathcal P_u(r,\beta)+\underline{\mathcal G}_v(r,\beta)\}$.  At the declared minimizer, attainment of the guard bound produces a feasible term of the original cut decomposition with exactly this value.  The two inequalities are equalities.
\end{proof}

If the right-hand side of \cref{eq:guard-localized-answer} is a known offset plus a statistic of $s_{\le h}$, the oracle answer reveals that statistic.  A recovery proof must still show that the fixed queries expose enough such statistics and that their increments identify every input character.

For edit distance, the constant guard $\bar y_t^{\,L-t}$ of \cref{sec:edit} gives
\[
 \ed(\bar y_t^{\,L-t},s_{>r})\ge L-t-\#_{\bar y_t}(s)+\#_{\bar y_t}(s_{\le r}).
\]
The objective in \cref{eq:guard-lower-objective} is therefore the function $F_t(r)$ from \cref{eq:edit-objective}, up to a term independent of $r$.  The earlier- and later-cut lemmas show that $J_t$ minimizes it, and the guard-length lemma gives equality at $J_t$. The localized answer exposes $B_t$, whose two-step differences recover the input bits.

For DTW, at each usable cut $h_i=m-C_i\ge\ell+1$ with $C_i\ge1$, the midpoint suffix yields the exact length term $\max\{C_i,m-r\}$ in \cref{lem:neutral-split}.  The alternating-run lower bound and its attaining path show that $h_i$ minimizes the resulting objective (when $C_i=0$, \cref{lem:alternating-run} applies directly at $h_i=m$).  The two choices $a=0,1$ expose $N_{11}(s_{\le h_i})$ and $N_{00}(s_{\le h_i})$, whose increments identify the next two-bit block.  Thus the two proofs share \cref{lem:guard-localization}, but not the arguments that verify its hypotheses or decode its statistics.

\paragraph{Extensions.} Several variants retain the same kind of cut decomposition as their basic counterparts: weighted edit distance, insertion--deletion distance, ERP, and finite $p$-DTW.  Recovery additionally requires a suitable guard bound and a prefix statistic that can be decoded from the localized answers; these ingredients are verified separately for each variant in \cref{app:weighted-lcs,app:erp,app:p-dtw}.  The LCS result follows through its relation to insertion--deletion distance, and the finite-alphabet result adapts the edit-side construction; see \cref{app:weighted-lcs,app:finite-alphabet}.  A general sufficient condition for latent decomposability and further examples appear in \cref{app:additional-notation}.

\phantomsection
\addcontentsline{toc}{section}{References}
\bibliographystyle{alpha}
\bibliography{references}

\appendix
\section{Additional Related Work}
\label{app:related-work}

\paragraph{Recovery for decomposable distances.} For decomposable distances, closely related recovery questions have long been studied in coin weighing~\cite{Bshouty2009}, group testing~\cite{AldridgeJohnsonScarlett2019}, and distance variants of Mastermind~\cite{FernandezWoodruffYasuda2019}.  For Hamming recovery on $\bits^n$, an information-theoretic argument gives an $\Omega(n/\log n)$ lower bound even for adaptive algorithms~\cite{ErdosRenyi1963,Bshouty2009}.  The matching lower bound of Fern\'andez et al.~\cite{FernandezWoodruffYasuda2019}, for fixed integer $p$ and fixed $\xi>0$, applies to adaptive randomized algorithms that return a vector within $\ell_p$ distance $k^{1-\xi}n^{1/p}$ of the hidden vector with probability at least $2/3$.  Their upper-bound framework also applies to suitable separable coordinatewise costs, including several M-estimators.

\paragraph{Resolving sets of Levenshtein graphs.} The Levenshtein graphs of Ruth and Lladser~\cite{RuthLladser2023} have as vertices all strings over a fixed alphabet with lengths in a given interval, and their edges join strings at edit distance one.  When the interval contains at least two lengths, graph distance equals edit distance.  Their resolving sets built from strings with at most two runs have size linear in the alphabet size in general.  Our $2n+2$ edit queries have length $2n$, so they are not vertices of the Levenshtein graph on binary strings of length at most $n$.  In their terms, the queries are vertices of the Levenshtein graph on binary strings of length at most $2n$ that distinguish all vertices of length at most $n$.

\paragraph{Distance-based embeddings and sequence similarity.} Wu et al.~\cite{WuEtAl2019} define random-string features given by the edit distance $d(x,\omega)$ from an input $x$ to a random string $\omega$, or by an exponential of this distance. With $K$ sampled strings, the raw-distance choice is exactly $\Phi_Q$ for a random anchor set $Q$; the exponential choice is a fixed entrywise transformation of this vector. Random warping series~\cite{WuEtAl2018} give the analogous construction for time series under DTW.  In both cases the anchors are random and their number is a tuning parameter. In databases, DTW has been indexed for time-series retrieval since~\cite{YiJagadishFaloutsos1998,Keogh2002}, and several edit-type distances were introduced for time series and trajectories, including ERP~\cite{ChenNg2004}, EDR~\cite{ChenOzsuOria2005}, and LCSS~\cite{VlachosKolliosGunopulos2002}; Ding et al.~\cite{DingEtAl2008} compare them experimentally.

\paragraph{Computational complexity and scope.} The classical edit and DTW recurrences compute distances on explicit inputs, a different resource from the number of scalar oracle calls used for recovering an unknown input sequence. Conditional lower bounds rule out strongly subquadratic algorithms under SETH for Levenshtein edit distance~\cite{BackursIndyk2018}, LCS~\cite{AbboudEtAl2015}, and broad families of edit, LCS, and DTW distances~\cite{BringmannKunnemann2015}.  These results concern evaluation time, whereas this paper concerns query complexity.

\section{A Sufficient Condition and Additional Distance Variants}
\label{app:additional-notation}

This appendix defines the distance variants used by the extension results and gives a general sufficient condition for latent decomposability.  The main text needs only edit distance and DTW.

\paragraph{Weighted edit and $\mathrm{ED}_a$.} A weighted edit distance assigns fixed local costs to insertions, deletions, and substitutions.  The $\mathrm{ED}_a$ distance of Goldenberg et al.~\cite{GoldenbergEtAl2023}, for $a\ge1$, gives cost one to each insertion or deletion and cost $1/a$ to an unequal substitution.  Thus $\mathrm{ED}_1$ is standard edit distance.  For two sequences $x$ and $y$ of equal length with $a\ge|x|$, a substitution-only alignment is optimal and $a\,\mathrm{ED}_a$ equals Hamming distance.  This is the normalization under which $\mathrm{ED}_a$ bridges Levenshtein and Hamming distance.

\paragraph{LCS and insertion--deletion distance.} $\operatorname{LCS}(x,y)$ is the maximum length of a common subsequence of $x$ and $y$~\cite{Hirschberg1975}. The weighted-edit extension uses the corresponding insertion--deletion distance
\begin{equation}
 d_{\mathrm{ID}}(x,y)=|x|+|y|-2\operatorname{LCS}(x,y).
 \label{eq:indel-lcs}
\end{equation}
It is exactly the edit cost when unequal substitutions are forbidden: retain a longest common subsequence and delete or insert every other character.  The raw LCS extension in \cref{thm:lcs-recovery} uses the similarity value directly and states that convention explicitly.

\paragraph{Edit distance with real penalty.} For a fixed reference (gap) value $g\in\R$, edit distance with real penalty (ERP) aligns two real sequences on the edit grid: a matched pair $(v,w)$ costs $|v-w|$, and an unmatched element $v$ costs the gap penalty $|v-g|$~\cite{ChenNg2004}.  We write $\erp{g}$ for the resulting dissimilarity. Chen and Ng define ERP for any fixed $g$ and choose $g=0$ in their application; we treat $g$ as a fixed known parameter.  The recovery extension in \cref{app:erp} covers every $g\in(0,1)$ and shows that the values $g\in\{0,1\}$ are information-theoretically unrecoverable.

\paragraph{Discrete Fr\'echet distance.} For two nonempty point sequences, discrete Fr\'echet distance minimizes, over the same monotone path convention, the maximum cell distance rather than the sum of cell distances~\cite{EiterMannila1994}.  It is therefore a bottleneck objective rather than the additive objective computed by the local comparison programs considered here.  It lies outside the sufficient condition below; we leave its status under \cref{def:sld} open.

\subsection{A sufficient condition for latent decomposability}

Bounded-local comparison programs provide a sufficient condition for \cref{def:sld}.

\begin{definition}[Bounded-local comparison program]
\label{def:local-comparison-program}
A \emph{bounded-local comparison program} has a fixed finite set of control states, fixed subsets of initial and accepting states, a fixed finite set of transition types, and a constant $\lambda$. On inputs $q$ and $s$, a configuration is $(i,j,\sigma)$, where $i$ and $j$ are consumed prefix lengths and $\sigma$ is a control state.  A transition increases $(i,j)$ by a nonzero vector in $\{0,\ldots,\lambda\}^2$.  Its feasibility and nonnegative cost depend only on its type, its incident states, and input characters within distance $\lambda$ of the incident coordinates.  The state sets, transition types, and $\lambda$ do not depend on the inputs.

An accepting comparison is a path from an initial state at coordinates $(0,0)$ to an accepting state at $(|q|,|s|)$.  The program computes $d$ if $d(q,s)$ is the minimum total transition cost of such a path.
\end{definition}

\begin{theorem}[Local comparison programs are latently decomposable]
\label{thm:cut-decomposition}
Every dissimilarity computed by a bounded-local comparison program is latently decomposable.
\end{theorem}

\begin{proof}
Fix $q=u\mid v$ and first suppose $v\ne\eps$.  In an accepting comparison, let $e$ be the first transition whose terminal query coordinate exceeds $|u|$, and let $r$ be its initial input coordinate.  Assign the transitions before $e$ to the prefix and assign $e$ and all later transitions to the suffix.  Because $e$ advances each coordinate by at most $\lambda$, its initial query coordinate lies within $\lambda$ positions of $|u|$.  The crossing type records the type and incident states of $e$, its coordinate offsets from $(|u|,r)$, and the boundaries of the two windows defined next, as bounded offsets.  Copy into $\beta$ the characters of $q$ within radius $2\lambda$ of $|u|$ and of $s$ within radius $2\lambda$ of $r$, truncating each window at the word boundaries.  Each window has at most $4\lambda+1$ positions within offset $\pm 2\lambda$, so taking $\lambda'=8\lambda+2$ in \cref{def:sld} accommodates both the offset bound and the at most $8\lambda+2$ recorded characters.

For fixed $(r,\beta)$, let the two terms in \cref{eq:cut-decomposition} be the minimum costs of prefix and suffix path fragments having that record, with $e$ charged to the suffix.  By monotonicity and the $\lambda$ inspection radius, the windows contain every character that $e$ can inspect and every character another transition can inspect across the cut.  Outside the windows the prefix uses only $u$ and $s_{\le r}$, and the suffix uses only $v$ and $s_{>r}$.  Any accepting path therefore gives one crossing and two fragments whose costs add.  Conversely, fragments with the same record concatenate at the states and transition stored in $\beta$. Minimizing in both directions proves \cref{eq:cut-decomposition}.  If $v=\eps$, take the single cut after the full query and an empty suffix fragment.
\end{proof}

\begin{corollary}
\label{cor:latent-variant-examples}
Every fixed weighted edit distance, $\mathrm{ED}_a$ for fixed finite $a\ge1$, and the insertion--deletion distance in \cref{eq:indel-lcs} are latently decomposable, and so is $\erp{g}$ for every fixed gap value $g$.  For every fixed finite $p\ge1$, the powered objective $d_{p\text{-}\mathrm{DTW}}^p$ in \cref{eq:p-dtw} is also latently decomposable.
\end{corollary}

\begin{proof}
Each stated dissimilarity is computed by a bounded-local comparison program.  A fixed weighted edit distance uses the same edit-grid comparison paths and empty boundary record as Levenshtein distance; only the local edge weights change.  The stated $\mathrm{ED}_a$ and insertion--deletion distances are special cases.  For $\erp{g}$, the comparison paths are again edit-grid paths: a horizontal or vertical step costs the gap penalty $|v-g|$ of the character it consumes, a diagonal step costs $|v-w|$, and the boundary record at a grid vertex is again empty.  For finite $p$, replacing the DTW cell cost $|q_i-s_j|$ by $|q_i-s_j|^p$ leaves the warping paths and the one-cell crossing unchanged.  The classification applies to the powered objective, while an exact oracle answer still determines that objective by taking the fixed known $p$th power. Thus \cref{thm:cut-decomposition} applies.
\end{proof}

Raw LCS enters the recovery result through the equal-length query conversion in \cref{thm:lcs-recovery}.

\section{Weighted-Edit and LCS Recovery Extensions}
\label{app:weighted-lcs}

This appendix proves that the binary edit construction from \cref{sec:edit} remains valid under every fixed substitution weight $\rho\in(0,2]$ (assuming exact oracle answers).  For $\rho>2$, a substitution is never cheaper than a deletion plus an insertion (cost $2$), so $d_\rho=d_2$ and the $\rho=2$ decoder applies directly; hence all $\rho>0$ are covered with threshold $\min(\rho,2)$.  The case $\rho=2$ gives insertion--deletion distance and, because all queries in this family have the same length, also yields a decoder for a raw LCS oracle through the standard equal-length conversion.

\subsection{Fixed weighted edit}

For a fixed known real $0<\rho\le2$, let $d_\rho$ be weighted edit distance with unit insertion and deletion costs, cost $\rho$ for an unequal substitution, and cost zero for an exact match.  For the analysis, fix $s\in\bits^{\le n}$, write $m=|s|$, and retain the notation from \cref{sec:edit}: $L=2n$, the alternating prefixes $\alpha_{\le t}$, alternating bits $y_t$, assigned positions $\pi_i(s)$, cuts $J_t$, and counts $B_t$. Use exactly the query family in \cref{eq:edit-queries}, namely
\begin{equation}
 q_{-1}=1^L,\qquad q_0=0^L,\qquad
 q_t=\alpha_{\le t}\bar y_t^{\,L-t}\quad(1\le t\le2n).
 \label{eq:weighted-edit-queries}
\end{equation}
Write $Z_t^{(\rho)}=d_\rho(q_t,s)$.

\begin{theorem}[Fixed weighted-edit recovery]
\label{thm:weighted-edit-recovery}
For every fixed known $0<\rho\le2$ and every integer $n\ge1$, the $2n+2$ deterministic non-adaptive binary queries in \cref{eq:weighted-edit-queries}, each of length $2n$, exactly recover every input sequence $s\in\bits^{\le n}$, including the empty sequence.  The decoder appends $y_t$ exactly when
\begin{equation}
 Z_{t-2}^{(\rho)}-Z_t^{(\rho)}=\rho,
 \qquad 1\le t\le2n.
 \label{eq:weighted-edit-decoder}
\end{equation}
The indices $-1$ and $0$ refer to the two constant calibration answers in \cref{eq:weighted-edit-queries}.
\end{theorem}

The only guard identity that changes numerically is the following.

\begin{lemma}
\label{lem:weighted-edit-constant}
For $c\in\bits$, every binary word $w$, every integer $k\ge0$, and every $0<\rho\le2$, one has $d_\rho(c^k,w)\ge k-|w|+\rho\#_{\bar c}(w)$. Equality holds whenever $k\ge|w|$.
\end{lemma}

\begin{proof}
Consider any alignment and let $D,I,S$ be its numbers of query deletions, insertions, and unequal substitutions.  Net length change gives $D-I=k-|w|$, and hence its cost is $D+I+\rho S=k-|w|+2I+\rho S$. Every occurrence of $\bar c$ in $w$ is created either by an insertion or by an unequal substitution, so $I+S\ge\#_{\bar c}(w)$.  Since $\rho\le2$, we also have $2I+\rho S\ge\rho(I+S)\ge\rho\#_{\bar c}(w)$. This proves the lower bound for every $k$.  If $k\ge|w|$, substitute a query $c$ at each occurrence of $\bar c$ in $w$, match every occurrence of $c$ in $w$, and delete the remaining $k-|w|$ query characters.  The resulting cost equals the displayed lower bound.
\end{proof}

Fix $1\le t\le2n$, drop the subscript $t$, and write $y$, $\bar y$, $J$, and $B$ for $y_t$, $\bar y_t$, $J_t$, and $B_t$. Define the weighted prefix potential
\begin{equation}
 F_t^{(\rho)}(r)=d_\rho(\alpha_{\le t},s_{\le r})+r-\rho\#_y(s_{\le r}),
 \qquad 0\le r\le m.
 \label{eq:weighted-edit-potential}
\end{equation}

\begin{lemma}
\label{lem:weighted-edit-reduction}
For every $1\le t\le2n$,
\begin{equation}
 Z_t^{(\rho)}\ge L-t-m+\rho\#_y(s)
 +\min_{0\le r\le m}F_t^{(\rho)}(r).
 \label{eq:weighted-edit-reduction}
\end{equation}
\end{lemma}

\begin{proof}
The path-splitting proof of \cref{lem:edit-concat} uses only additivity of edit-grid edge weights, so it applies without change to $d_\rho$.  Apply the universal lower bound in \cref{lem:weighted-edit-constant} to the suffix at every competing cut and use $\#_y(\suf{s}{r})=\#_y(s)-\#_y(s_{\le r})$.  Collecting the cut-independent terms gives \cref{eq:weighted-edit-reduction}.
\end{proof}

\begin{lemma}
\label{lem:weighted-edit-earlier}
For every $0\le r\le J$,
\begin{equation}
 F_t^{(\rho)}(r)=t-\rho\#_y(s_{\le r})
 \ge t-\rho B=F_t^{(\rho)}(J).
 \label{eq:weighted-edit-earlier}
\end{equation}
\end{lemma}

\begin{proof}
Because $r\le J$, the prefix $s_{\le r}$ is a subsequence of $\alpha_{\le t}$, so deleting the $t-r$ unused query characters gives an alignment of cost $t-r$.  This alignment is optimal even when $\rho<1$: for any alignment from a length-$t$ word to a length-$r$ word, its query deletions and insertions satisfy $D-I=t-r$, and therefore its cost obeys $D+I+\rho S=t-r+2I+\rho S\ge t-r$. Thus $d_\rho(\alpha_{\le t},s_{\le r})=t-r$.  Substitution into \cref{eq:weighted-edit-potential} gives the first equality in \cref{eq:weighted-edit-earlier}.  Since $s_{\le r}$ is a prefix of $s_{\le J}$ and $\rho>0$, $\#_y(s_{\le r})\le\#_y(s_{\le J})=B$ gives the inequality.  Applying the same exact subsequence cost at $r=J$ gives the final equality.
\end{proof}

For later cuts, use the pair counts of \cref{sec:edit}.  Thus $N_{a/b}$ counts aligned pairs with query entry $a$ and input entry $b$, where a dash denotes a gap. The exact-match word retains precisely the exact matches $y/y$ and $\bar y/\bar y$.

\begin{lemma}
\label{lem:weighted-edit-later}
For every $r>J$, one has $F_t^{(\rho)}(r)\ge F_t^{(\rho)}(J)$.
\end{lemma}

\begin{proof}
Take an optimal weighted-edit alignment from $\alpha_{\le t}$ to $s_{\le r}$.  The deletion-stability statement in \cref{lem:edit-deletion} depends only on greedy positions in the public alternating word and therefore applies to the exact-match word of this weighted alignment. Exactly as in \cref{lem:edit-exact-match}, deleting the nonexact input entries gives
\begin{equation}
 N_{y/y}\le B+N_{-/\bar y}+N_{y/\bar y}.
 \label{eq:weighted-edit-exact-bound}
\end{equation}
Indeed, $r>J$ implies that $s_{\le r}$ and $s$ have the same time-$t$ greedy cut and the same value of $B_t$. The exact-match word is a subsequence of $\alpha_{\le t}$, so all of its assigned positions are at most $t$ and its $y_t$-count is $N_{y/y}$.  Among the deleted input entries, precisely the $-/\bar y$ and $y/\bar y$ pairs contain $\bar y$; each such deletion can increase this count by at most one, while deleting a $y$ cannot increase it.

We now include every pair type in the weighted accounting.  The alignment cost, input length, input $y$-count, and query length are respectively
\begin{align*}
 d_\rho(\alpha_{\le t},s_{\le r})
 &=N_{\bar y/-}+N_{y/-}+N_{-/\bar y}+N_{-/y}
   +\rho N_{\bar y/y}+\rho N_{y/\bar y},\\
 r&=N_{y/y}+N_{\bar y/\bar y}+N_{y/\bar y}+N_{\bar y/y}+N_{-/\bar y}+N_{-/y},\\
 \#_y(s_{\le r})&=N_{y/y}+N_{\bar y/y}+N_{-/y},\\
 t&=N_{y/y}+N_{\bar y/\bar y}+N_{y/\bar y}+N_{\bar y/y}+N_{y/-}+N_{\bar y/-}.
\end{align*}
Since \cref{lem:weighted-edit-earlier} gives $F_t^{(\rho)}(J)=t-\rho B$, substituting the four expansions and collecting each pair type yields
\begin{align}
 F_t^{(\rho)}(r)-F_t^{(\rho)}(J)
 &=\rho\bigl(B-N_{y/y}+N_{y/\bar y}\bigr)
   +2N_{-/\bar y}+(2-\rho)N_{-/y}.
 \label{eq:weighted-edit-column-difference}
\end{align}
The query-deletion and exact-$\bar y$ coefficients $[N_{\bar y/-}]=[N_{y/-}]=[N_{\bar y/\bar y}]=[N_{\bar y/y}]=0$ cancel. The coefficients of $N_{y/y},N_{y/\bar y},N_{-/\bar y},N_{-/y}$ are, respectively, $-\rho,\rho,2,2-\rho$, and the remaining constant is $\rho B$. By \cref{eq:weighted-edit-exact-bound},
\begin{align*}
 F_t^{(\rho)}(r)-F_t^{(\rho)}(J)
 &\ge -\rho N_{-/\bar y}+2N_{-/\bar y}+(2-\rho)N_{-/y}\\
 &=(2-\rho)(N_{-/\bar y}+N_{-/y})\ge0.
\end{align*}
At $\rho=2$ the last lower bound is zero, so later cuts may tie the greedy cut while the greedy cut still attains the minimum and yields the stated answer formula.
\end{proof}

\begin{lemma}[Weighted answer formula]
\label{lem:weighted-edit-profile}
For every $1\le t\le2n$,
\begin{equation}
 Z_t^{(\rho)}=L-m+\rho\bigl(\#_{y_t}(s)-B_t\bigr).
 \label{eq:weighted-edit-profile}
\end{equation}
Moreover, with the base-query answers at indices $-1$ and $0$,
\begin{equation}
 Z_{t-2}^{(\rho)}-Z_t^{(\rho)}
 =\rho(B_t-B_{t-2})
 =\rho(J_t-J_{t-1})\in\{0,\rho\}
 \label{eq:weighted-edit-difference}
\end{equation}
for every $1\le t\le2n$.
\end{lemma}

\begin{proof}
By \cref{lem:weighted-edit-earlier,lem:weighted-edit-later}, the greedy cut $J_t$ attains the minimum in \cref{eq:weighted-edit-reduction}.  Its potential is $t-\rho B_t$.  Moreover, \cref{lem:edit-guard-covers-suffix} gives $L-t\ge m-J_t$, so equality holds in \cref{lem:weighted-edit-constant} at this cut. The split at $J_t$ therefore matches the lower bound, and direct substitution gives $Z_t^{(\rho)}=L-t-m+\rho\#_{y_t}(s)+t-\rho B_t$, which is \cref{eq:weighted-edit-profile}.

For $t\ge3$, the alternating bits at $t-2$ and $t$ agree, so both $L-m$ and the whole-sequence character count cancel.  For $t=1$, $y_1=0$ and \cref{lem:weighted-edit-constant} gives $Z_{-1}^{(\rho)}=d_\rho(1^L,s)=L-m+\rho\#_0(s)$, which is the answer formula with $B_{-1}=0$.  For $t=2$, the corresponding base is $Z_0^{(\rho)}=d_\rho(0^L,s)=L-m+\rho\#_1(s)$ and $B_0=0$. Thus the first equality in \cref{eq:weighted-edit-difference} holds at every index.

The counting argument in \cref{lem:edit-phase-difference} is also independent of edit weights.  For $t\ge2$, at times $t-1$ and $t$, the alternating word presents $\bar y_t$ and then $y_t$; only a character assigned position $t$ enters the $y_t$-count, so $B_t-B_{t-2}=J_t-J_{t-1}\in\{0,1\}$.  For $t=1$, $B_{-1}=J_0=0$ gives the same identity directly, proving the remaining claims.
\end{proof}

\begin{proof}[Proof of \cref{thm:weighted-edit-recovery}]
The queries in \cref{eq:weighted-edit-queries} are fixed before any answer is observed. By \cref{lem:weighted-edit-profile}, the decoder in \cref{eq:weighted-edit-decoder} emits a bit exactly when $t=\pi_i(s)$ for the next input character $s_i$, and then $s_i=y_t$.  \Cref{lem:edit-coverage} is purely combinatorial and shows that $\pi_i(s)\le2i$.  Thus all $m\le n$ bits, in order, are emitted by time $2n$, and no extra bit is emitted.  When $s=\eps$, every query is transformed to the input sequence by deleting its $L$ characters, so every answer equals $L$ and every tested difference is zero. The fixed family has $2n+2$ binary queries, all of length $L=2n$.
\end{proof}

\subsection{\texorpdfstring{$\mathrm{ED}_a$}{EDa} and insertion--deletion distance}

We use the $\mathrm{ED}_a$ and insertion--deletion conventions from \cref{app:additional-notation}.

\begin{corollary}[$\mathrm{ED}_a$ recovery]
\label{cor:eda-recovery}
For every fixed known finite $a\ge1$ and every $n\ge1$, the queries in \cref{eq:weighted-edit-queries} exactly recover every input sequence in $\bits^{\le n}$ from an exact $\mathrm{ED}_a$ oracle.  The scheme uses $2n+2$ non-adaptive binary queries of length $2n$ and no auxiliary character.
\end{corollary}

\begin{proof}
Set $\rho=1/a\in(0,1]$ in \cref{thm:weighted-edit-recovery}.  The decoder may compare the exact answer difference with $1/a$, or equivalently multiply every exact oracle answer by the fixed known value $a$ and compare with one.  The result applies to every finite $a$.
\end{proof}

\begin{lemma}
\label{lem:weighted-edit-indel}
For all finite binary sequences $x,y$, one has $d_2(x,y)=d_{\mathrm{ID}}(x,y)$.
\end{lemma}

\begin{proof}
An insertion--deletion alignment is allowed by weighted edit at $\rho=2$, so $d_2(x,y)\le d_{\mathrm{ID}}(x,y)$.  Conversely, replace every unequal substitution in any $d_2$ edit script by one deletion and one insertion at the same location.  The replacement has the same cost two and yields an insertion--deletion script, so $d_{\mathrm{ID}}(x,y)\le d_2(x,y)$.  The two inequalities prove equality.  The standard LCS expression for insertion--deletion distance follows by retaining a longest common subsequence and deleting or inserting every character outside it.
\end{proof}

\begin{corollary}[Insertion--deletion recovery]
\label{cor:indel-recovery}
For every $n\ge1$, $2n+2$ deterministic non-adaptive binary $d_{\mathrm{ID}}$ queries of length $2n$ exactly recover every input sequence in $\bits^{\le n}$, including the empty sequence.  The decoder appends $y_t$ exactly when $d_{\mathrm{ID}}(q_{t-2},s)-d_{\mathrm{ID}}(q_t,s)=2$.
\end{corollary}

\begin{proof}
Combine \cref{thm:weighted-edit-recovery,lem:weighted-edit-indel} at $\rho=2$.
\end{proof}

\subsection{Recovery from a raw LCS oracle}

Because every query in \cref{eq:weighted-edit-queries} has the same length $L$, its insertion--deletion answer satisfies
\begin{equation}
 d_{\mathrm{ID}}(q_t,s)=L+m-2\operatorname{LCS}(q_t,s).
 \label{eq:lcs-query-indel}
\end{equation}
The unknown length $m$ is therefore the same additive term in every answer and cancels in differences of answers.

\begin{theorem}[Raw LCS-oracle recovery]
\label{thm:lcs-recovery}
For every $n\ge1$, the $2n+2$ deterministic non-adaptive binary queries in \cref{eq:weighted-edit-queries}, each of length $2n$, exactly recover every input sequence $s\in\bits^{\le n}$, including the empty sequence, from an exact raw LCS oracle.  If $W_t=\operatorname{LCS}(q_t,s)$, the decoder appends $y_t$ exactly when
\begin{equation}
 W_t-W_{t-2}=1.
 \label{eq:lcs-decoder}
\end{equation}
\end{theorem}

\begin{proof}
Subtract \cref{eq:lcs-query-indel} at $t$ and $t-2$ and use \cref{cor:indel-recovery} to obtain $W_t-W_{t-2}=\bigl(d_{\mathrm{ID}}(q_{t-2},s)-d_{\mathrm{ID}}(q_t,s)\bigr)/2 =J_t-J_{t-1}\in\{0,1\}$. The same identity covers $t=1,2$: the two base answers are $W_{-1}=\operatorname{LCS}(1^L,s)=\#_1(s)$ and $W_0=\operatorname{LCS}(0^L,s)=\#_0(s)$.  Equivalently, substituting \cref{eq:weighted-edit-profile} at $\rho=2$ into \cref{eq:lcs-query-indel} gives the answer formula
\begin{equation}
 \operatorname{LCS}(q_t,s)=\#_{\bar y_t}(s)+B_t,
 \label{eq:lcs-profile}
\end{equation}
with the declared base values $B_{-1}=B_0=0$.

Consequently \cref{eq:lcs-decoder} emits exactly $s_i$ at times $t=\pi_i(s)$. Coverage by position $2n$, the query count, query length, and non-adaptivity are exactly as in the proof of \cref{thm:weighted-edit-recovery}.  For the empty input sequence every raw LCS answer is zero, so the decoder emits nothing.
\end{proof}

\section{Recovery from Edit Distance with Real Penalty}
\label{app:erp}

This appendix extends the binary edit construction of \cref{sec:edit} to edit distance with real penalty (ERP) for every fixed known gap value $g\in(0,1)$.  The two binary query characters $0$ and $1$ are replaced by the two values $g^-=g-\delta$ and $g^+=g+\delta$ with $\delta=\min(g,1-g)$, which are symmetric about $g$; we call this a \emph{mirror substitution}.  The same $2n+2$ query sequences and the same differences of answers two indices apart then recover every input sequence.  The values $g\in\{0,1\}$ are excluded for an information-theoretic reason recorded in \cref{rem:erp-endpoints}: at $g=0$ the oracle depends only on the number of ones in the input sequence, and at $g=1$ only on the number of zeros.  For $g\notin[0,1]$, distinct binary inputs remain distinguishable, but $0$ and $1$ lie on the same side of $g$, so mirror substitution does not apply directly; as in \cref{app:weighted-lcs,app:p-dtw}, oracle outputs are assumed exact.

\subsection{The matching form and the mirror pair}

We use the ERP convention of \cref{app:additional-notation}: for the fixed gap value $g$, an alignment charges $|v-w|$ for a matched pair and the gap penalty $|v-g|$ for an unmatched element, and $\erp{g}$ is the minimum alignment cost.  An alignment is a monotone one-to-one partial matching of the two sequences, so ERP can be rewritten as a maximization over matchings.  Write $\tau_g(x)=\sum_i|x_i-g|$ for the total gap penalty of $x$, and $\sigma_g(v,w)=|v-g|+|w-g|-|v-w|$ for the saving obtained by matching $v$ with $w$ instead of paying both gap penalties; $\sigma_g\ge0$ by the triangle inequality.

\begin{lemma}
\label{lem:erp-dual}
For all finite real sequences $x$ and $y$, including empty ones,
\begin{equation}
 \erp{g}(x,y)=\tau_g(x)+\tau_g(y)-\max_{M}\sum_{(i,j)\in M}\sigma_g(x_i,y_j),
 \label{eq:erp-dual}
\end{equation}
where $M$ ranges over monotone one-to-one partial matchings of $x$ and $y$.
\end{lemma}

\begin{proof}
An alignment with matched pair set $M$ costs
\[
 \sum_{(i,j)\in M}|x_i-y_j|
 +\Bigl(\tau_g(x)-\!\!\sum_{(i,j)\in M}\!\!|x_i-g|\Bigr)
 +\Bigl(\tau_g(y)-\!\!\sum_{(i,j)\in M}\!\!|y_j-g|\Bigr)
 =\tau_g(x)+\tau_g(y)-\!\!\sum_{(i,j)\in M}\!\!\sigma_g(x_i,y_j).
\]
Minimizing the left side over alignments is maximizing the saving over matchings.
\end{proof}

\begin{lemma}
\label{lem:erp-mirror}
Fix $g\in(0,1)$ and put $\delta=\min(g,1-g)>0$, $g^-=g-\delta$, and $g^+=g+\delta$. Then
\begin{equation}
 \sigma_g(g^-,0)=\sigma_g(g^+,1)=2\delta,
 \qquad
 \sigma_g(g^-,1)=\sigma_g(g^+,0)=0.
 \label{eq:erp-mirror}
\end{equation}
Moreover $g^-=0$ when $g\le\tfrac12$ and $g^+=1$ when $g\ge\tfrac12$, so at most one of the two mirror characters lies outside $\bits$, and at $g=\tfrac12$ the pair is $(0,1)$.
\end{lemma}

\begin{proof}
Since $\delta\le g$ and $\delta\le1-g$, the four values are direct computations: $\sigma_g(g^-,0)=\delta+g-(g-\delta)=2\delta$, $\sigma_g(g^+,1)=\delta+(1-g)-(1-g-\delta)=2\delta$, $\sigma_g(g^-,1)=\delta+(1-g)-(1-g+\delta)=0$, and $\sigma_g(g^+,0)=\delta+g-(g+\delta)=0$.  If $g\le\tfrac12$, then $\delta=g$ and $g^-=0$; if $g\ge\tfrac12$, then $\delta=1-g$ and $g^+=1$.
\end{proof}

For example, at $g=\tfrac14$ we have $\delta=\tfrac14$, $g^-=0$, and $g^+=\tfrac12$; the query $0101$ becomes $0\,\tfrac12\,0\,\tfrac12$, and matching a query character $\tfrac12$ with an input character $1$ saves $2\delta=\tfrac12$ relative to leaving both unmatched, while matching it with an input character $0$ saves nothing.  Thus a mirror character behaves, up to the factor $2\delta$, exactly like the bit it replaces.

\subsection{The mirrored query family}

Let $\varphi$ map $g^-\mapsto0$ and $g^+\mapsto1$, and let $\varphi^{-1}$ act on binary words characterwise.  Fix an input sequence $s\in\bits^{\le n}$ and write $m=|s|$.  The mirrored query family applies $\varphi^{-1}$ to the family in \cref{eq:edit-queries}:
\begin{equation}
 \hat q_t=\varphi^{-1}(q_t)\qquad(t\in\{-1,0,1,\ldots,2n\}),
 \qquad L=2n.
 \label{eq:erp-queries}
\end{equation}
Every mirror character has gap penalty $|g^\pm-g|=\delta$, so $\tau_g(\hat q_t)=\delta L$ for every query in the family.  Write $\hat Z_t=\erp{g}(\hat q_t,s)$ and retain $\pi_i(s)$, $y_t$, $\bar y_t$, $J_t$, and $B_t$ from \cref{sec:edit}, together with the convention $\bar y_{-1}=\bar y_1=1$ and $\bar y_0=\bar y_2=0$ for the two constant calibration queries.

\begin{theorem}[ERP recovery]
\label{thm:erp-recovery}
For every fixed known gap value $g\in(0,1)$ and every integer $n\ge1$, the $2n+2$ deterministic non-adaptive queries in \cref{eq:erp-queries}, each of length $2n$, exactly recover every input sequence $s\in\bits^{\le n}$, including the empty sequence, from an exact $\erp{g}$ oracle.  For $1\le t\le2n$, the decoder appends $y_t$ exactly when $\hat Z_{t-2}-\hat Z_t=2\delta$.  At most one query character lies outside $\bits$, and none does at $g=\tfrac12$.
\end{theorem}

The proof rests on the following answer formula; the decoding argument is then the one of \cref{sec:edit}.

\begin{lemma}[ERP answer formula]
\label{lem:erp-profile}
For every $t\in\{-1,0,1,\ldots,2n\}$,
\begin{equation}
 \hat Z_t=\delta L+\tau_g(s)
 -2\delta\bigl(\#_{\bar y_t}(s)+B_t\bigr),
 \label{eq:erp-profile}
\end{equation}
with the constant calibration values $B_{-1}=B_0=0$.
\end{lemma}

\begin{proof}
By \cref{lem:erp-mirror}, a pair formed from a mirror query character and a binary input character has saving $2\delta$ if $\varphi$ of the query character equals the input character, and saving $0$ otherwise.  Hence, for a monotone matching $M$ between $\hat q_t$ and $s$, the total saving is $2\delta$ times the number of pairs that agree after applying $\varphi$, and these pairs form a common subsequence of $q_t$ and $s$; conversely, every common subsequence of $q_t$ and $s$ is such a matching.  The maximum saving in \cref{eq:erp-dual} is therefore exactly $2\delta\operatorname{LCS}(q_t,s)$.  For $1\le t\le2n$, the LCS answer formula \cref{eq:lcs-profile}, which is the LCS form of the statement that the cut at $J_t$ is optimal (\cref{thm:lcs-recovery}), gives $\operatorname{LCS}(q_t,s)=\#_{\bar y_t}(s)+B_t$; substituting this and $\tau_g(\hat q_t)=\delta L$ into \cref{eq:erp-dual} gives \cref{eq:erp-profile}.  For $t=-1$ the query is $(g^+)^L$, the pairs with positive saving are exactly those matching a $g^+$ with an input character $1$, and $\operatorname{LCS}(1^L,s)=\#_1(s)$ since $L\ge m$; this is \cref{eq:erp-profile} with $\bar y_{-1}=1$ and $B_{-1}=0$.  The case $t=0$ is symmetric with $(g^-)^L$ and $\#_0(s)$.
\end{proof}

\begin{proof}[Proof of \cref{thm:erp-recovery}]
All queries are fixed before any answer is observed.  For $t\ge3$, positions $t-2$ and $t$ carry the same alternating bit, so $\delta L$, $\tau_g(s)$, and $\#_{\bar y_t}(s)$ cancel in \cref{eq:erp-profile}, leaving $\hat Z_{t-2}-\hat Z_t=2\delta\,(B_t-B_{t-2})$; the constant calibration values extend this to $t\in\{1,2\}$.  The counting argument of \cref{lem:edit-phase-difference} does not depend on the distance and gives $B_t-B_{t-2}=J_t-J_{t-1}\in\{0,1\}$, so the tested difference lies in $\{0,2\delta\}$ and equals $2\delta$ exactly when $t=\pi_i(s)$ for the next input character $s_i$, whose value is the known bit $y_t$.  By \cref{lem:edit-coverage}, $\pi_i(s)\le2i\le2n$ for all $m\le n$ characters, so all characters are emitted in order and nothing else is emitted.  When $s=\eps$, every answer equals $\delta L$ and no character is emitted.  The family has $2n+2$ queries of length $L=2n$ over the alphabet $\{g^-,g^+\}$, and by \cref{lem:erp-mirror} at most one of these two characters lies outside $\bits$.
\end{proof}

\subsection{The gap values $g\in\{0,1\}$}

\begin{remark}
\label{rem:erp-endpoints}
At $g=0$ the mirror pair degenerates ($\delta=0$), and no other query family can succeed. Indeed, $\sigma_0(v,0)=|v|+0-|v|=0$ for every real $v$, and the gap penalty of an input character zero is $|0-0|=0$.  Hence, in \cref{eq:erp-dual}, removing from any monotone matching every pair whose input character is zero changes neither the saving nor $\tau_0(s)$, and the remaining pairs form a monotone matching with the subsequence of ones; conversely, every such matching is a matching with $s$.  Therefore $\erp{0}(q,s)=\erp{0}\bigl(q,1^{\#_1(s)}\bigr)$ for every real query $q$.  By \cref{eq:oracle-equivalence}, all binary input sequences with equal one-counts are oracle-equivalent, for instance $01\equiv10$, so exact recovery on $\bits^{\le n}$ is impossible for $n\ge2$ regardless of the query family.  The case $g=1$ is symmetric with the roles of zeros and ones exchanged.  Since $\erp{g}$ is latently decomposable for every fixed $g$ (\cref{cor:latent-variant-examples}), these two values show that latent decomposability does not by itself imply oracle identifiability.
\end{remark}

\section{Recovery from Finite \texorpdfstring{$p$}{p}-DTW}
\label{app:p-dtw}

We extend the construction of \cref{sec:dtw} to every fixed known finite $p\ge1$ and retain the midpoint notation $\mu=1/2$. For the convention in \cref{eq:p-dtw}, define the scaled powered answer
\begin{equation}
 \widetilde d_p(q,s)=2^p d_{p\text{-}\mathrm{DTW}}(q,s)^p,
 \qquad M_p=2^p.
 \label{eq:pdtw-scaled}
\end{equation}
For query characters in $\{0,1,\mu\}$ and binary input characters, the three possible scaled local costs are
\begin{equation}
 \begin{array}{c|ccc}
 \text{cell type}&\text{exact binary match}&\text{midpoint--binary}&
 \text{two different bits}\\
 \hline
 \text{scaled cost}&0&1&M_p.
 \end{array}
 \label{eq:pdtw-local-costs}
\end{equation}
Indeed, multiplying $0^p,(1/2)^p,1^p$ by $2^p$ gives $0,1,2^p$. The condition $p\ge1$ is exactly what ensures $M_p\ge2$.  An exact $d_{p\text{-}\mathrm{DTW}}$ oracle determines \cref{eq:pdtw-scaled} exactly by taking the $p$th power and multiplying by the fixed known constant $2^p$.

Use without change the queries from \cref{eq:dtw-queries}:
\begin{equation}
 T_{b,k}=b\mu^k,
 \qquad
 P_{a,i}=(a\mu)^i\mu^{\,n-2i},
 \label{eq:pdtw-queries}
\end{equation}
where $b,a\in\bits$, $0\le k\le n-1$, and $1\le i\le\lfloor n/2\rfloor$.

\begin{theorem}[Finite $p$-DTW recovery]
\label{thm:pdtw-recovery}
For every fixed known $1\le p<\infty$ and every integer $n\ge1$, at most
\begin{equation}
 2n+2\left\lfloor\frac n2\right\rfloor\le3n
 \label{eq:pdtw-query-count}
\end{equation}
deterministic non-adaptive queries exactly recover every nonempty binary input sequence of unknown length at most $n$ from an exact $p$-DTW oracle.  Every query has length at most $n$, and the only auxiliary character is $1/2$.
\end{theorem}

For the remainder of this appendix, fix an input sequence $s=s_1\cdots s_m\in\bits^m$, where $1\le m\le n$.

\subsection{A generalized alternating-run identity}

Fix $a\in\bits$, put $b=1-a$, and retain $U_{a,i}=(a\mu)^i$.  For every nonempty binary word $w$ containing $a$, define
\begin{equation}
 \eta_a^{(p)}(w)=
 \begin{cases}
 0,&w_1=a,\\
 M_p,&w\text{ begins with a singleton }b\text{-run},\\
 M_p-1,&w\text{ begins with a }b\text{-run of length at least two}.
 \end{cases}
 \label{eq:pdtw-correction}
\end{equation}

\begin{lemma}
\label{lem:pdtw-alternating-run}
For every $i\ge1$ and every nonempty binary word $w$ containing $a$,
\begin{equation}
 \widetilde d_p(U_{a,i},w)
 \ge i+N_{bb}(w)+\eta_a^{(p)}(w).
 \label{eq:pdtw-run-lower}
\end{equation}
If $|w|\le2i$, equality holds:
\begin{equation}
 \widetilde d_p(U_{a,i},w)
 =i+N_{bb}(w)+\eta_a^{(p)}(w).
 \label{eq:pdtw-run-equality}
\end{equation}
\end{lemma}

\begin{proof}[Proof of the lower bound]
Consider an arbitrary warping path $W$.  For query row $\theta$, let $I_\theta$ be the nonempty interval of input columns visited in that row.  Odd rows carry $a$ and even rows carry $\mu$.  By \cref{eq:pdtw-local-costs}, the path cost is exactly
\begin{align}
 \mathrm{cost}(W)
 &=\sum_{\theta\text{ even}}|I_\theta|
   +M_p\sum_{\theta\text{ odd}}|\{j\in I_\theta:w_j=b\}|\notag\\
 &=i+\sum_{\theta\text{ even}}(|I_\theta|-1)
   +M_p\sum_{\theta\text{ odd}}|\{j\in I_\theta:w_j=b\}|.
 \label{eq:pdtw-residual-cost}
\end{align}
Reserve the first term as one base unit for each of the $i$ midpoint rows.  Every extra midpoint cell supplies one residual unit, and every $a$--$b$ mismatch cell supplies $M_p$ residual units.

For every edge $w_jw_{j+1}=bb$, the path has a unique step that advances from input column $j$ to $j+1$.  Charge one residual unit according to that step:
\begin{enumerate}[label=(\roman*)]
 \item a horizontal step in a midpoint row charges its arrival midpoint cell;
 \item a horizontal step in an odd row charges its departure mismatch cell;
 \item a diagonal step into an odd row charges its arrival mismatch cell;
 \item a diagonal step into a midpoint row charges its departure mismatch cell in the preceding odd row.
\end{enumerate}
These cases exhaust horizontal and diagonal input advances and the two possible row types.  Distinct horizontal midpoint advances have distinct arrival cells.  A mismatch cell can be charged only by the $bb$ edge immediately to its left or the one immediately to its right, so it receives at most two unit charges.  Since $M_p\ge2$, those charges do not exceed its residual-cost capacity.  Thus the residual cost pays for all $N_{bb}(w)$ edges.

If $w$ starts with $b$, the forced cell $(1,1)$ is an $a$--$b$ mismatch and supplies $M_p$ residual units.  For a singleton leading $b$-run, that cell has no incident $bb$ edge and all $M_p$ units remain.  For a longer leading $b$-run, only the first $bb$ edge can charge the cell, leaving at least $M_p-1$ units.  These residual amounts are exactly \cref{eq:pdtw-correction}, proving \cref{eq:pdtw-run-lower}.  The capacity argument applies to every real $M_p\ge2$: it compares nonnegative real costs with at most two unit charges.
\end{proof}

\begin{proof}[Proof of attainment in \cref{lem:pdtw-alternating-run}]
Use the run-skeleton assignment in \cref{lem:dtw-row-budget}.  That lemma is purely combinatorial: it assigns input runs to alternating query rows, proves that the number of used rows is at most $|w|$, and records the parity of the last used row.  Hence under $|w|\le2i$, the same skeleton fits the $2i$ rows of $U_{a,i}$ for every $p$.

The modified costs under this assignment are as follows.  An ordinary $a$-run lies on an odd row and costs zero. An ordinary $b$-run, say the $j$th run of length $\ell_j$, lies on a midpoint row and costs
\begin{equation}
 \ell_j=1+(\ell_j-1),
 \label{eq:pdtw-ordinary-run-cost}
\end{equation}
namely the row's base unit plus one unit for each internal $bb$ edge.  If $w$ begins with a singleton $b$-run, the forced mismatch in row~1 costs $M_p$, after which the following $a$-run is traversed horizontally in that same odd row at zero cost.  This leading run has no $bb$ edge and contributes precisely $\eta_a^{(p)}(w)=M_p$.

If the leading $b$-run has length $\ell_1\ge2$, visit its first character in row~1, move diagonally to midpoint row~2 and its second character, and finish the run horizontally. The cost is $M_p+(\ell_1-1)=1+(\ell_1-1)+(M_p-1)$. The three terms on the right are the base unit of row~2, all $\ell_1-1$ internal $bb$ edges, and the correction $M_p-1$.  This accounting is consistent even though row~2 visits only $\ell_1-1$ cells: the first $bb$ edge is paid by one unit of the initial mismatch cost.

It remains to place every unused query row and reach the required bottom-right cell.  If $w$ ends in $a$, the skeleton ends on an odd row.  Stack all remaining rows at the last input character.  Every unused midpoint row contributes its already-budgeted base unit one, every unused odd row costs zero, and the path ends at $(2i,|w|)$.  If $w$ ends in $b$, stop after the preceding $a$-run, stack complete pairs of a midpoint row and an odd row on its last $a$-character until row $2i-1$, and then enter the terminal $b$-run diagonally in row $2i$ and traverse it horizontally.  The row-budget and parity conclusions of \cref{lem:dtw-row-budget} guarantee that these pairs fit.  Again, each stacked midpoint row costs its one base unit, each stacked odd row costs zero, and the terminal run has the ordinary cost in \cref{eq:pdtw-ordinary-run-cost}.

The resulting path uses all $i$ midpoint base units, pays one additional unit for every $bb$ edge, pays the appropriate leading correction, and ends at the bottom-right cell. Its cost matches \cref{eq:pdtw-run-lower}, proving equality.
\end{proof}

The lower bound holds for arbitrary $|w|$; equality uses the row budget $|w|\le2i$.

\subsection{Neutral tails and prefix localization}

\begin{lemma}
\label{lem:pdtw-neutral-split}
For every nonempty query word $u$, binary input sequence $s\in\bits^m$, and integer $C\ge1$,
\begin{equation}
 \widetilde d_p(u\mu^C,s)=
 \min_{1\le j\le m}
 \left\{\widetilde d_p(u,\pre{s}{j})+\max\{C,m-j\}\right\}.
 \label{eq:pdtw-neutral-split}
\end{equation}
\end{lemma}

\begin{proof}
Every midpoint--binary cell has scaled powered cost one by \cref{eq:pdtw-local-costs}.  For an upper bound, concatenate an optimal path for $u$ against $\pre{s}{j}$ with a path through the $C$ midpoint rows and the remaining $m-j$ input columns.  This tail has exactly $\max\{C,m-j\}$ cells: enter diagonally when $j<m$ and stack rows at the last input column when $j=m$.

For the lower bound, split any complete path at its first entry into the midpoint tail. A diagonal entry into input column $j+1\ge2$ leaves a prefix path through $\pre{s}{j}$ and a tail with at least $\max\{C,m-j\}$ cells.  This is the term for $j$.  A vertical entry at column $j$ leaves a prefix path through $\pre{s}{j}$ and a tail with at least $\max\{C,m-j+1\}\ge\max\{C,m-j\}$ cells, lower-bounding the term for $j$.  These are the two possible first-entry types, so every path lower-bounds the displayed minimum.
\end{proof}

For each index $i$ of the queries $P_{a,i}$, retain $C_i=n-2i$ and $h_i=m-C_i$, and write $\widetilde H_{a,i}=\widetilde d_p(P_{a,i},s)$.

\begin{proposition}[Finite-$p$ answer formula for $P_{a,i}$]
\label{prop:pdtw-profile}
If $h_i\ge1$ and $\pre{s}{h_i}$ contains $a$, then
\begin{equation}
 \widetilde H_{a,i}
 =C_i+i+N_{bb}(\pre{s}{h_i})
  +\eta_a^{(p)}(\pre{s}{h_i}),
 \qquad b=1-a.
 \label{eq:pdtw-profile}
\end{equation}
\end{proposition}

\begin{proof}
Write $U=U_{a,i}$, $C=C_i$, $h=h_i$, and $w=\pre{s}{h}$.  Since $m\le n$, $h=m-(n-2i)\le2i$, so the attaining half of \cref{lem:pdtw-alternating-run} applies to $w$.  If $C=0$, then $P_{a,i}=U$ and $h=m$, and \cref{eq:pdtw-run-equality} gives \cref{eq:pdtw-profile} directly.

Assume $C\ge1$.  Since $m=C+h$, \cref{lem:pdtw-neutral-split} gives
\begin{equation}
 \widetilde H_{a,i}=C+\min_{1\le j\le m}
 \left\{\widetilde d_p(U,\pre{s}{j})+(h-j)_+\right\}.
 \label{eq:pdtw-localization-minimum}
\end{equation}
At $j=h$, the attaining path gives inner value $i+N_{bb}(w)+\eta_a^{(p)}(w)$.  If $j<h$, horizontally extend any path against $\pre{s}{j}$ through the final midpoint row until input column $h$.  Each added cell costs one, so $\widetilde d_p(U,w)\le\widetilde d_p(U,\pre{s}{j})+h-j$. The left side equals the value attained at $j=h$, so no earlier cut is better.  If $j>h$, the longer prefix still contains $a$, has the same initial-run correction as $w$, and has at least $N_{bb}(w)$ equal-$b$ edges.  The unrestricted lower bound in \cref{eq:pdtw-run-lower} therefore gives $\widetilde d_p(U,\pre{s}{j})\ge i+N_{bb}(w)+\eta_a^{(p)}(w)$. Thus no later cut is better either.  The value attained at $j=h$ in \cref{eq:pdtw-localization-minimum} proves \cref{eq:pdtw-profile}.
\end{proof}

\subsection{Calibration from the queries $T_{b,k}$}

Let $\widetilde R_{b,k}=\widetilde d_p(T_{b,k},s)$.

\begin{lemma}
\label{lem:pdtw-threshold}
Suppose that the first run of $s$ is $b_0^\ell$.  For every $0\le k\le n-1$,
\begin{equation}
 \widetilde R_{b_0,k}=k\quad\Longleftrightarrow\quad k\ge m-\ell,
 \qquad
 \widetilde R_{1-b_0,k}>k.
 \label{eq:pdtw-threshold}
\end{equation}
The queries $T_{0,0}=0$ and $T_{1,0}=1$ satisfy
\begin{equation}
 \widetilde R_{0,0}=M_p\#_1(s),
 \qquad
 \widetilde R_{1,0}=M_p\#_0(s).
 \label{eq:pdtw-singletons}
\end{equation}
\end{lemma}

\begin{proof}
Each of the $k$ midpoint rows has a visited cell of cost one, giving the universal lower bound $k$.  If the first query character is $1-b_0$, the forced cell $(1,1)$ additionally costs $M_p>0$, so the answer is strictly larger than $k$.

Now let the first query character be $b_0$.  If $k\ge m-\ell$, traverse the first run on the first row at zero cost and cover the remaining $m-\ell$ input columns with the $k$ midpoint rows.  The latter part uses exactly $\max\{k,m-\ell\}=k$ midpoint cells, including by stacking rows at the last column when $m=\ell$, and hence has cost $k$.

Conversely, suppose $k<m-\ell$.  If any midpoint row makes a horizontal input advance, then the midpoint rows visit at least $k+1$ cells and already cost more than $k$. Otherwise those rows introduce at most $k$ input columns.  Because more than $k$ input columns follow the first run, the first row must visit a character beyond that run and pay a mismatch cost $M_p$, in addition to the $k$ midpoint base units.  In either case the answer exceeds $k$.

For $k=0$, the only query row visits every input column.  Its cells comparing two different bits cost $M_p$ and its equal cells cost zero, which gives \cref{eq:pdtw-singletons}.  Exact division by the fixed known $M_p$ recovers both character counts and hence $m$.
\end{proof}

At $k=n-1$, one has $n-1\ge m-\ell$, so \cref{lem:pdtw-threshold} uniquely identifies the first bit $b_0$.  The least $k$ for which its answer equals $k$ is $m-\ell$, and therefore calibration also recovers the first-run length $\ell$.

\subsection{Prefix statistics and complete decoding}

\begin{proof}[Proof of \cref{thm:pdtw-recovery}]
Assume first that the calibrated input sequence is nonconstant.  Put $a_0=1-b_0$ and
\begin{equation}
 e_p=\begin{cases}
 M_p,&\ell=1,\\
 M_p-1,&\ell\ge2.
 \end{cases}
 \label{eq:pdtw-known-correction}
\end{equation}
At every usable cut $h_i\ge \ell+1$, the prefix contains both bits.  Applying \cref{prop:pdtw-profile} first with $a=b_0$, whose correction is zero, and then with $a=a_0$, whose correction is $e_p$, gives
\begin{align}
 N_{a_0a_0}(\pre{s}{h_i})
 &=\widetilde H_{b_0,i}-C_i-i,
 \label{eq:pdtw-profile-a0}\\
 N_{b_0b_0}(\pre{s}{h_i})
 &=\widetilde H_{a_0,i}-C_i-i-e_p.
 \label{eq:pdtw-profile-b0}
\end{align}
Thus the two answers $\widetilde H_{0,i}$ and $\widetilde H_{1,i}$ expose $V_i=(N_{00},N_{11})(\pre{s}{h_i})$ exactly; the resulting edge counts are integers.

The decoder is the one in \cref{alg:dtw-recovery} with $R,H,2,e$ replaced by $\widetilde R,\widetilde H,M_p,e_p$.  The answers $\widetilde R_{0,0}$ and $\widetilde R_{1,0}$ first recover the two character counts and $m$.  The answers $\widetilde R_{b,k}$ then recover $b_0$ and $\ell$.  If $\ell=m$, the input sequence is the constant word $b_0^m$.  Otherwise the decoder knows the prefix $b_0^\ell a_0$; if its length is $m$, the first opposite bit is terminal and recovery is complete.

Suppose a suffix remains, and write $f=\ell+1$.  The sampled cuts $h_i=2i-(n-m)$ increase by two.  Their largest value is $m$ when $n$ is even and $m-1$ when $n$ is odd.  In the odd case a remaining suffix implies $f\le m-1$, so in both parities there is a usable cut.  The first such cut is $f$ or $f+1$.  At $f$, its prefix statistic is already determined by the known prefix $b_0^\ell a_0$.  At $f+1$, the one new bit is $a_0$ exactly when the $a_0a_0$ component of the exposed prefix statistic increases by one; otherwise it is $b_0$.

Every consecutive pair of usable cuts adds two input bits.  If the previously recovered last bit is $z$ and the new block is $xy$, the new edges are $zx$ and $xy$. Consequently the increment table is exactly the combinatorial table in \cref{eq:dtw-increment-table}: its entries count $00$ and $11$ edges and do not depend on local DTW costs or on $p$.  For each fixed state $z$, its four entries are distinct, so the next block is uniquely recovered from $V_i-V_{i-1}$.

When $n$ is even, the last sampled cut equals $m$, so these steps recover the whole input sequence.  When $n$ is odd, the last sampled cut equals $m-1$; if one character remains, the total counts from \cref{eq:pdtw-singletons} determine whether it is zero or one.  For $n=1$, there are no queries $P_{a,i}$, but every nonempty input sequence has $m=1$ and is settled by $\widetilde R_{0,0}$ and $\widetilde R_{1,0}$.  These arguments also cover a constant input sequence, a terminal first opposite bit, and both possible first usable cuts.

All queries in \cref{eq:pdtw-queries} are fixed before any answers are observed.  There are $2n$ queries $T_{b,k}$ and $2\lfloor n/2\rfloor$ queries $P_{a,i}$, proving \cref{eq:pdtw-query-count}.  Each $T_{b,k}$ has length at most $n$, each $P_{a,i}$ has length $n$, and the query alphabet is $\{0,1,1/2\}$.  This completes the proof of \cref{thm:pdtw-recovery}.
\end{proof}

\section{Finite-Alphabet Extension for Edit Distance}
\label{app:finite-alphabet}

Let $\Gamma$ be a known alphabet with $|\Gamma|\ge2$, and let $s\in\Gamma^{\le n}$ with $m=|s|$.  For distinct $a,b\in\Gamma$, let $\mathrm{proj}_{a,b}(s)$ delete all characters outside $\{a,b\}$.  We recover every such projection. Characters outside the selected pair are assigned to the next alternating-word position and treated as substitutions by the greedy rule below.

Fix an orientation $(a,b)$, let $\alpha^{a,b}=abab\cdots$, and write $\alpha^{a,b}_{\le t}$ for its length-$t$ prefix, $y_t^{a,b}$ for its final character, and $c_t^{a,b}$ for the other pair character.  For $x\in\Gamma^*$ define
\begin{equation}
 \pi^{a,b}_0(x)=0,\qquad
 \pi^{a,b}_i(x)=\min\{u>\pi^{a,b}_{i-1}(x):
 x_i\notin\{a,b\}\ \text{or}\ \alpha^{a,b}_u=x_i\}.
 \label{eq:pair-greedy-position}
\end{equation}
Thus an outside character is assigned the position immediately after its predecessor and is treated as a substitution.  Define $J_t^{a,b}$ as the number assigned through position $t$ and $B_t^{a,b}=\#_{y_t^{a,b}}(\pre{s}{J_t^{a,b}})$.

With $L=2n$, use the $2n$ nonconstant queries
\begin{equation}
 q_t^{a,b}=\alpha^{a,b}_{\le t}(c_t^{a,b})^{L-t},\qquad1\le t\le2n,
 \label{eq:pair-queries}
\end{equation}
with answers $Z_t^{a,b}:=\ed(q_t^{a,b},s)$ for $1\le t\le2n$, together with the two constant answers $Z_{-1}^{a,b}:=\ed(b^L,s)$ and $Z_0^{a,b}:=\ed(a^L,s)$. Thus $Z_{t-2}^{a,b}$ uses the same guard character as $q_t^{a,b}$ for every $1\le t\le2n$: $b$ at odd indices and $a$ at even indices.  The underlying constant queries $a^L,b^L$ can be shared across pairs.

\begin{lemma}
\label{lem:pair-deletion}
Fix $(a,b)$ and $t$.  Deleting the current alternating character $y_t^{a,b}$ from a word does not increase $B_t^{a,b}$.  Deleting $c_t^{a,b}$ or a character outside $\{a,b\}$ increases it by at most one.
\end{lemma}

\begin{proof}
For a character $\gamma\in\Gamma$, let $f_\gamma(p)$ be the next position assigned by this greedy rule after $p$. From \cref{eq:pair-greedy-position},
\[
 f_\gamma(p)=p+1\quad\text{if }\gamma\notin\{a,b\}
 \text{ or }\alpha^{a,b}_{p+1}=\gamma,
 \qquad
 f_\gamma(p)=p+2\quad\text{otherwise}.
\]
The map is monotone, and whenever $0\le p-p'\le2$ it satisfies $0\le f_\gamma(p)-f_\gamma(p')\le2$.  For an outside character this is immediate because both positions increase by one.  For $\gamma\in\{a,b\}$, the two starting positions have either the same parity, in which case both increments agree, or opposite parity, in which case the increments are one and two in the compensating order.

Write $\pi_i=\pi_i^{a,b}(x)$.  Suppose the $h$th character is deleted.  Assigned positions before $h$ are unchanged.  If $h=|x|$, there are no later positions to shift and the claimed bounds on $B_t^{a,b}$ are immediate.  Otherwise, the old position of the first corresponding later character is $f_{x_{h+1}}(f_{x_h}(\pi_{h-1}))$, while its new position is $f_{x_{h+1}}(\pi_{h-1})$.  Since $f_{x_h}(\pi_{h-1})-\pi_{h-1}\in\{1,2\}$, the preceding property shows that this character moves left by at most two.  Applying the same property inductively to each subsequent character preserves that bound.

Every occurrence of $y_t^{a,b}$ is assigned to an alternating-word position with the same parity as $t$.  Hence at most one previously uncounted occurrence can cross the threshold, namely from position $t+2$ to $t$.  Deleting $c_t^{a,b}$ or an outside character removes no counted $y_t^{a,b}$, so $B_t^{a,b}$ increases by at most one.  If a counted $y_t^{a,b}$ is deleted, its removal offsets the only possible new entry.  If the deleted $y_t^{a,b}$ was uncounted, it lay at position at least $t+2$; every later $y_t^{a,b}$ occurrence lay at least at $t+4$ and remains beyond $t$ after a shift of at most two.  Thus deleting $y_t^{a,b}$ cannot increase $B_t^{a,b}$.
\end{proof}

\begin{lemma}
\label{lem:pair-greedy-cut}
For every $1\le t\le2n$,
\[
 \ed(q_t^{a,b},s)=
 \ed(\alpha^{a,b}_{\le t},\pre{s}{J_t^{a,b}})
 +\ed((c_t^{a,b})^{L-t},\suf{s}{J_t^{a,b}}).
\]
\end{lemma}

\begin{proof}
Fix $t$ and abbreviate $A=\alpha^{a,b}_{\le t}$, $y=y_t^{a,b}$, $c=c_t^{a,b}$, $J=J_t^{a,b}$, and $B=B_t^{a,b}$.  For each cut $0\le r\le m$ set $F(r)=\ed(A,s_{\le r})+\#_c(s_{\le r})$.  The boundary identity in \cref{lem:edit-concat} and the universal lower bound in \cref{lem:edit-constant} give $\ed(q_t^{a,b},s)\ge L-t-\#_c(s)+\min_{0\le r\le m}F(r)$. We first show that $J$ minimizes $F$.

\emph{Earlier cuts.}  Let $r\le J$.  We show $F(r)=t-\#_y(s_{\le r})$ by matching upper and lower bounds on $\ed(A,s_{\le r})$.  For the upper bound, align each input character $s_i$ with $i\le r$ to the query position $\pi_i^{a,b}(s)\le t$: a pair character is an exact match there and an outside character is a substitution.  Deleting the other $t-r$ query characters gives an alignment of cost $t-r+\#_*(s_{\le r})$, where $\#_*(w)$ denotes the number of characters of $w$ outside $\{a,b\}$.  For the lower bound, consider any alignment from $A$ to $s_{\le r}$ with $M$ exact matches, $S$ substitutions, $D$ query deletions, and $I$ insertions.  Then $t=M+S+D$ and $r=M+S+I$, so its cost is $S+D+I=t-M+I\ge t-M$.  Since $A$ contains only $a$ and $b$, no outside input character lies in an exact match, so $M\le r-\#_*(s_{\le r})$. Hence $\ed(A,s_{\le r})=t-r+\#_*(s_{\le r})$.  Since $r=\#_y(s_{\le r})+\#_c(s_{\le r})+\#_*(s_{\le r})$, this gives
\[
 F(r)=t-\#_y(s_{\le r})\ge t-\#_y(s_{\le J})=t-B=F(J).
\]

\emph{Later cuts.}  Let $r>J$.  Truncating $s$ after $r>J$ characters does not change the assigned positions of its first $J+1$ characters, so $J_t^{a,b}(s_{\le r})=J$ and $B_t^{a,b}(s_{\le r})=B$.  Take an optimal alignment from $A$ to $s_{\le r}$, write $*$ for any outside input character, and let $N_{x/z}$ count aligned pairs with query entry $x$ and input entry $z$, where $-$ denotes a gap.  Retain the input entries of the $y/y$, $c/c$, $y/*$, and $c/*$ pairs, in order, to form a word $E$.  Let $p_1<p_2<\cdots<p_{|E|}\le t$ be the query positions of these pairs.  These positions need not be the greedy positions of $E$, but they bound them from above:
\begin{equation}
 \pi_i^{a,b}(E)\le p_i\qquad(1\le i\le|E|).
 \label{eq:pair-retained-upper}
\end{equation}
Indeed, assume $\pi_{i-1}^{a,b}(E)\le p_{i-1}$, with $\pi_0^{a,b}(E)=0=:p_0$.  The position $p_i$ exceeds $p_{i-1}\ge\pi_{i-1}^{a,b}(E)$, and it is admissible in \cref{eq:pair-greedy-position}: either $E_i$ is an outside character, or $\alpha^{a,b}_{p_i}=E_i$ because the pair is an exact match.  Since the greedy rule chooses the least admissible position, $\pi_i^{a,b}(E)\le p_i$.  By \cref{eq:pair-retained-upper}, every character of $E$ is assigned a position at most $t$, so $J_t^{a,b}(E)=|E|$ and $B_t^{a,b}(E)=\#_y(E)=N_{y/y}$.

To obtain $E$ from $s_{\le r}$, delete $c$'s from $-/c,y/c$ pairs, $y$'s from $-/y,c/y$ pairs, and outside characters precisely from $-/*$ pairs. Applying \cref{lem:pair-deletion} one deletion at a time gives $N_{y/y}\le B+N_{-/c}+N_{y/c}+N_{-/*}$. The alignment identities, including pairs with an outside character, then simplify to
\[
 F(r)-(t-B)
 =B-N_{y/y}+N_{y/c}+2N_{-/c}+N_{-/y}+N_{-/*}
 \ge N_{-/c}+N_{-/y}\ge0.
\]
Thus no later cut improves on $J$.

It remains to check that the lower bound is attained there.  If $J=m$, the suffix is empty.  Otherwise, each greedy-position increment is at most two, and the next character is assigned after position $t$, so $t<\pi^{a,b}_{J+1}(s)\le2(J+1)$.  Hence $t\le2J+1$ and $L-t-(m-J)\ge2n-m-J-1\ge2(n-m)\ge0$. The guard is therefore at least as long as the suffix at cut $J$, so equality holds in \cref{lem:edit-constant}.  Since $J$ minimizes $F$, its split attains the boundary lower bound and is optimal.
\end{proof}

At the localized cut,
\begin{equation}
 Z_t^{a,b}=\ed(q_t^{a,b},s)
 =L-\#_{c_t^{a,b}}(s)-B_t^{a,b}.
 \label{eq:pair-profile}
\end{equation}
The difference $Z_{t-2}^{a,b}-Z_t^{a,b}$ equals one exactly when the character assigned to position $t$ is $y_t^{a,b}$.  An outside character can be assigned at position $t$ but produces zero.  Since consecutive assigned positions differ by at most two, the emitted sequence through position $2n$ is exactly $\mathrm{proj}_{a,b}(s)$.

\begin{lemma}
\label{lem:pair-merge}
The collection $\{\mathrm{proj}_{a,b}(s):\{a,b\}\subseteq\Gamma\}$ uniquely determines $s$.
\end{lemma}

\begin{proof}
Reconstruct from left to right.  The projections reveal every character count.  For a nonempty remaining suffix $w$, let $S(w)$ be the characters still present.  If $|S(w)|=1$, the suffix is constant.  Otherwise its first character is the unique $x\in S(w)$ such that $\mathrm{proj}_{x,b}(w)$ begins with $x$ for every $b\in S(w)\setminus\{x\}$.  The true first character has this property; every other candidate $z$ fails on the pair containing $z$ and the true first character.  Output $x$, delete its leading occurrence from projections involving $x$, and repeat.
\end{proof}

\begin{theorem}[Finite-alphabet edit recovery]
\label{thm:finite-alphabet}
For a known alphabet $\Gamma$ with $|\Gamma|\ge2$ and every $n\ge1$, every input sequence in $\Gamma^{\le n}$ is recovered by at most $2n\binom{|\Gamma|}{2}+|\Gamma|$ deterministic non-adaptive edit-distance queries of length $2n$.
\end{theorem}

\begin{proof}
Run \cref{eq:pair-queries} for one orientation of every unordered pair and decode its projection by \cref{eq:pair-profile}.  Use only the shared collection $\{a^L:a\in\Gamma\}$ for calibration, giving $2n\binom{|\Gamma|}{2}+|\Gamma|$ queries.  Merge the projections by \cref{lem:pair-merge}.  The empty input sequence gives empty projections and is recovered as well.
\end{proof}

\section{Open Problems}
\label{app:open-problems}

The results leave several directions open.  What additional structural conditions guarantee that some guard selects a predictable optimal cut?  More generally, when does bounded-crossing structure imply oracle identifiability?  It need not: discrete Fr\'echet distance cannot distinguish run expansions with the same condensed expression~\cite{HuEtAl2023}, and ERP with $g\in\{0,1\}$, although latently decomposable, retains only one character count of the input sequence (\cref{cor:latent-variant-examples,rem:erp-endpoints}).  For non-additive objectives such as discrete Fr\'echet distance, where exact recovery may already fail, the corresponding questions are which distinctions the oracle retains and how efficiently its equivalence classes can be recovered.  The query bounds remain a logarithmic factor above the $\Omega(n/\log n)$ information-theoretic lower bound.  For a known alphabet $\Gamma$, the pairwise-projection construction uses $O(|\Gamma|^2n)$ queries; optimizing the dependence on $|\Gamma|$ is open.  Our binary edit-distance queries have length $2n$, whereas the quadratic constructions of~\cite{HuEtAl2023,RuthLladser2023} stay within $\bits^{\le n}$; whether $O(n)$ binary queries of length at most $n$ suffice remains open.  Extending the probe--guard DTW construction beyond binary inputs (even to ternary sequences) and determining whether $O(n)$ queries suffice for ERP when $g\notin[0,1]$ are also open.

\section*{AI Acknowledgment}
\addcontentsline{toc}{section}{AI Acknowledgment}
We used OpenAI GPT-5.6 (via ChatGPT Pro) to assist in developing proof ideas. We used OpenAI Codex and Anthropic Claude Fable~5 and Opus~5.5 to help restructure, draft and polish the writeup. The authors checked and revised all AI-assisted output and take full responsibility for the paper's correctness, originality, and integrity, including its proofs and references.

\end{document}